\documentclass[aps,prl,10pt,twocolumn,showpacs,showkeys,superscriptaddress]{revtex4-2}

\usepackage{amssymb}
\usepackage{mathtools}

\usepackage{graphicx}
\usepackage[nopatch=footnote]{microtype}

\newcommand{\prmr}{{\rm{p}}}
\newcommand{\acrcy}{\mathcal{A}}

\begin{document}

\title{Error Catastrophe with Increasing Copying Fidelity}

\author{Yoshiya J. Matsubara}
\email{yoshiyam@uchicago.edu}
\affiliation{Department of Physics, University of Chicago, USA}
\author{Nobuto Takeuchi}
\email{nobuto.takeuchi@auckland.ac.nz}
\affiliation{School of Biological Sciences, University of Auckland, Private Bag 92019, Auckland 1142, New Zealand}
\affiliation{Research Center for Complex Systems Biology, Universal Biology Institute, University of Tokyo, Komaba 3-8-1, Meguro-ku, Tokyo 153-8902, Japan}
\author{Kunihiko Kaneko}
\email{kaneko@complex.c.u-tokyo.ac.jp}
\affiliation{The Niels Bohr Institute, University of Copenhagen, Blegdamsvej 17, Copenhagen, 2100-DK, Denmark}
\affiliation{Research Center for Complex Systems Biology, Universal Biology Institute, University of Tokyo, Komaba 3-8-1, Meguro-ku, Tokyo 153-8902, Japan}

\date{\today}

\begin{abstract}
Eigen’s error threshold limits information replication when the copying error rate is too high. Here we show that sequence information can also be lost when the error rate becomes too low, owing to product inhibition.
Explicit polymerization kinetics can reopen this error-rate window through innate proofreading, allowing sequence information to be maintained for longer templates.
Our results suggest that weak molecular recognition, despite its associated high copying error rates, may have been advantageous for early template replicators.
\end{abstract}


\maketitle

Faithful replication of sequence information requires a population of templates to both reproduce accurately and undergo selective amplification. Understanding the physical constraints on these processes is a central problem in the theory of molecular replication, and in elucidating how accurate replication could have emerged~\cite{andrieux2008nonequilibrium,genthon2025nonequilibrium}.

In a pioneering analysis of the physical constraints on molecular replication, Eigen introduced the quasispecies model (QSM) to describe faithful sequence replication in the presence of thermodynamically unavoidable copying errors~\cite{eigen1971selforganization, eigen1989molecular}. As the copying error rate increases, the population undergoes an error catastrophe in which sequence information is lost. This transition occurs above an error threshold, which decreases with increasing template length.

Continuous template replication is also constrained by product inhibition~\cite{tupper2021rolling,luther1998surface,von1991parabolic}. After template-directed polymerization, the product--template duplex must dissociate before another replication cycle can begin. Under prebiotically plausible conditions without sophisticated mechanisms, this dissociation can be extremely slow, particularly for strongly paired duplexes. Consequently, product inhibition can change exponential replication into parabolic (sub-exponential) growth~\cite{luther1998surface,von1991parabolic}. Theoretical studies have shown that selection among parabolically growing replicators can lead to what Szathm{\'a}ry calls ``survival of everybody''~\cite{Eigen1978TheHypercycle, szathmary1989sub, szathmary1991simple, varga1997extremum,von2001selection,takeuchi2012reply, paczko2024stochastic}, thereby weakening selective amplification and hindering the maintenance of sequence information.

\begin{figure}
    \centering
     \includegraphics[width=8.6cm]{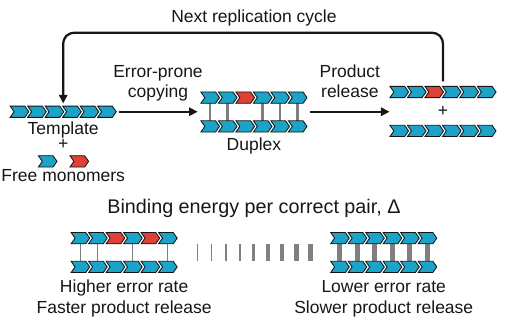}
    \caption{Schematic of template replication and the thermodynamic trade-off between copying fidelity and product release.
 Replication proceeds through cycles of templated polymerization and subsequent duplex dissociation, after which the released strands enter the next round of replication. Red and blue tiles denote monomer species, while the gray bar thickness indicates molecular recognition strength. Increasing $\Delta$ (thicker gray lines) reduces copying errors and slows dissociation even for the same duplex.
}
    \label{fig:qsm-schematics}
\end{figure}

Error catastrophe and product inhibition are inseparably linked via the binding energy between paired monomers~\cite{rosenberger2021self, hopfield1974kinetic, ouldridge2017fundamental, poulton2019nonequilibrium}. Accuracy of template replication increases as correct monomer pairs bind more strongly relative to incorrect pairs. However, this gain in accuracy comes at the cost of aggravated product inhibition because the more stable template–product duplex dissociates more slowly (Fig.\,\ref{fig:qsm-schematics}). %

In this Letter, we show that the thermodynamic coupling between copying accuracy and product release gives rise to an error threshold below which sequence information is lost through product inhibition. We call it the \textit{lower} error threshold to distinguish it from Eigen's \textit{upper} error threshold. We show that the lower threshold can exceed Eigen's upper threshold, in which case sequence information cannot be maintained at any error rate. We then show that the proofreading mechanism identified in our previous study of template-directed polymerization~\cite{matsubara2023avoidance} can reopen the viable error-rate window.

In our template population model, ${\rm{X}}_i$
is a sequence of $L$ monomers denoted by $i \in \{ 0,1\}^L$. A new sequence is produced by two steps of reactions: first, a sequence ${\rm{X}}_j$ serves as the template for the synthesis of
another sequence ${\rm{X}}_i$, yielding the template--product duplex ${\rm{C}}_{i,j}$.
Secondly, the complex ${\rm{C}}_{i,j}$ unbinds into two sequences ${\rm{X}}_{i}$ and ${\rm{X}}_{j}$, but these two sequences rebind to form the complex. The chemical reaction scheme is described as
\begin{align*}
    {\rm{X}}_j
     \xrightleftharpoons[\delta]{\omega_{i,j}} {\rm{C}}_{i,j} \xrightleftharpoons[\hat{k}_f(j)]{\hat{k}_r(i,j)} {\rm{X}}_{i} + {\rm{X}}_{j}, %
\end{align*}
where $\omega_{i,j}$ represents the production rate of ${\rm{X}}_{i}$ directed by ${\rm{X}}_{j}$, and $\delta$ is the rate constant for the backward reaction. We assume $\delta = 0$ unless otherwise stated.
The production rate is given by $\omega_{i,j} = k_p f(j) \mu^{h_{i,j}} (1-\mu)^{L-h_{i,j}}$, where $k_p$ sets the overall timescale of template production. We set ${k_p}^{-1} = 1$ as the time unit unless otherwise stated. $f(j)$ is an efficiency of the sequence $j$ as a template, which is interpreted as the ``fitness'' of the sequence $j$ in the QSM,
 represented as $f(j) \equiv f_0$ if $j=\{0\}^L$ (called the master sequence); otherwise, $f(j) \equiv f_1<f_0$ (we set $f_0= 1$ and $f_1 = 0.1$ unless otherwise noted). Next, the thermodynamically inevitable error occurs at each monomer with the rate $\mu$ during the replication. %
Thus, the probability of synthesis of a sequence $i$ directed by $j$ is given by $\mu^{h_{i,j}} (1-\mu)^{L-h_{i,j}}$, where $h_{i,j}$ is the Hamming distance between sequences $i$ and $j$.
The error rate $\mu$ is determined by the free-energy difference $\Delta$ ($\geq 0$) between correct and incorrect pairs. The rates of correct and incorrect monomer joining are proportional to $e^{\Delta}$ and $1$, respectively. Thus, the error rate (see End Matter for the microscopic assumption)
is given by
\begin{equation}
    \mu = \frac{1}{1+e^\Delta}.
\end{equation}

The rate of unbinding between sequences ${\rm{X}}_{i}$ and ${\rm{X}}_{j}$, $\hat{k}_r(i,j)$, is likewise controlled by $\Delta$, the same free-energy difference that determines the error rate $\mu$:
as a common kinetic assumption~\cite{hopfield1974kinetic, rosenberger2021self, todisco2024transient},
the unbinding rate $\hat{k}_r(i,j)$ is given by the exponential of the free energy of pairings between ${\rm{X}}_{i}$ and ${\rm{X}}_{j}$
,
\begin{equation}
    \hat{k}_r(i,j)= k_r \exp \left( -(L-h_{i,j}) \Delta \right),
\end{equation}
where %
$(L-h_{i,j})$ means the number of correct pairs between two sequences ${\rm{X}}_{i}$ and ${\rm{X}}_{j}$; i.e., unbinding is slower for a complex with more correct pairs that are energetically stable.

The binding rate constant for sequence $j$ %
is given by
\begin{equation}
    \hat{k}_f(j) = k_f f(j),
\end{equation}
where $k_f$ is a constant. Here, the efficiency of sequence $j$ as a template, $f(j)$, is necessary for the thermodynamic consistency of the reaction system (see End Matter).

In the model, from now on, we consider the open boundary condition: %
all of the chemical species are diluted with the rate $\phi$, i.e., we consider the chemostat condition:
\begin{equation*}
    \label{eq:4c}
    \quad {\rm{X}}_{i} \overset{\phi}{\rightarrow} \varnothing, \quad {\rm{C}}_{i,j}\overset{\phi}{\rightarrow} \varnothing %
\end{equation*}
The dilution rate $\phi$ is adjusted such that the total concentration of sequences,
\begin{equation}
\chi \equiv \sum_{i \in \{0,1\}^L} \left[ x_{i} + 2\sum_{j \in \{0,1\}^L} c_{i,j} \right]
\end{equation}
is maintained at a constant value at the steady state. We set $\chi = 1$ as the concentration unit unless otherwise stated. %

Then, the rate equations for the concentrations of a sequence $x_{i}$ and a complex $c_{i,j}$ are
\begin{widetext}
\begin{equation}
    \begin{aligned}
        \dot{x}_i &=& -&\overbrace{k_p f(i) x_i}^{\text{production}} &+& \overbrace{k_r \sum_j e^{-\Delta (L-h_{i,j})} (c_{i,j}+c_{j,i})}^{\text{unbinding}} &-& \overbrace{k_f x_i \sum_j\bigl(f(i)+f(j)\bigr)x_j}^{\text{binding}} &-&\overbrace{\phi x_i}^{\text{dilution}}, \\
        \dot{c}_{i,j} &=& &\omega_{i,j} x_j &-& k_r e^{-\Delta (L-h_{i,j})} c_{i,j} &+& k_f f(j) x_i x_j &-&\phi c_{i,j},
    \end{aligned}
    \label{eq:pi}
\end{equation}
\end{widetext}
where %
$\phi = \frac{k_p}{\chi}\sum_{i \in \{0,1\}^L} f(i) x_i$.
In Eq.\,\ref{eq:pi}, the first term represents the production of a sequence, and the second and third terms represent the unbinding and binding between two sequences, respectively.

In the present model, the accuracy of replicated information (denoted by $\acrcy$) is defined as the average similarity of all sequences to the master sequence  $S_0 = \{0\}^L$~\cite{tarazona1992error}.
\begin{equation}
    \acrcy \equiv \sum_{i \in \{0,1\}^L} \Bigl(1 - 2 \frac{h_{0,i}}{L}\Bigr) \frac{x_{i}^{tot}}{\chi} ,
    \label{eq:acrcy}
\end{equation}
where $x_i^{tot} = x_i + \sum_{j \in \{0,1\}^L} (c_{i,j}+c_{j,i})$, $\chi = \sum_{i \in \{0,1\}^L} x_{i}^{tot}$, and $h_{0,i}$ is the Hamming distance between the master sequence and sequence $i$. For example, $\acrcy=1$ if all sequences are the master sequence, whereas $\acrcy=0$ for a population random with respect to the master sequence. Thus, a finite $\acrcy>0$ indicates maintenance of master-sequence information in the quasispecies.

\begin{figure*}
    \centering
    \includegraphics[width=15.2cm]{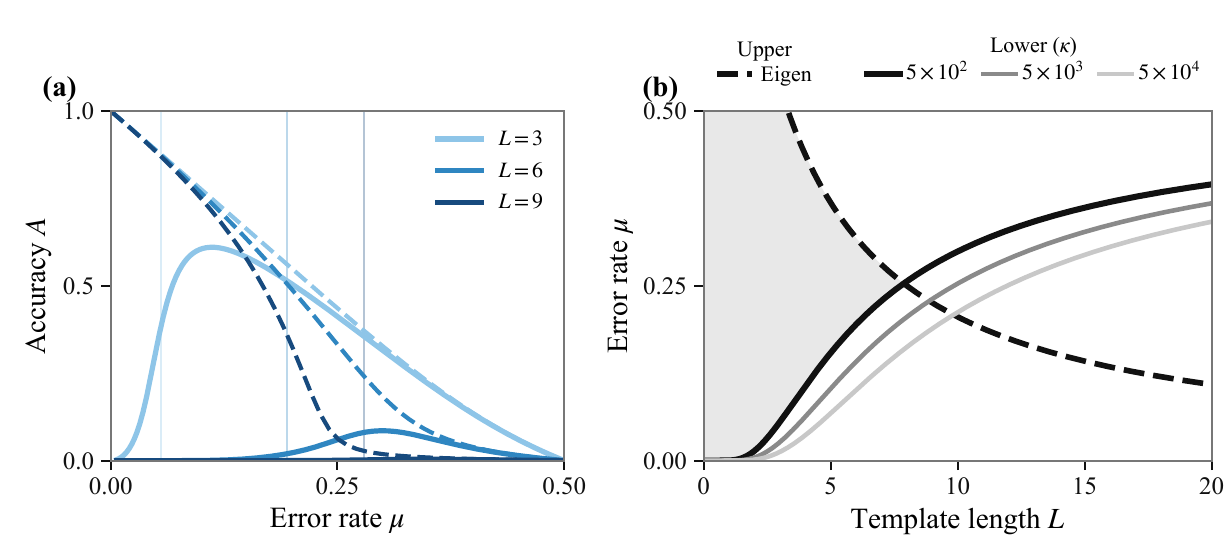}
    \caption{(a) Accuracy of replicated information $\acrcy$ depending on the error rate $\mu$ at each monomer addition. The solid lines show results for the template population model with a finite dissociation rate ($k_f\chi/k_p = 1$ and $k_r/k_p = 100$), when the template lengths are $L=3,6$ or $9$. The dashed lines show the corresponding QSM results for the same template lengths ($k_r \to \infty$). Each vertical line marks the lower error threshold for the corresponding template length $L$. For $L=9$ with product inhibition, no error-rate window maintains sequence information, and $\acrcy$ remains near zero. (b) The upper and lower error thresholds depend on the template length $L$. The `upper' one (Eigen's error threshold) is $\mu \lesssim 1 - W ^{-\frac{1}{L}}$%
    , and the lower one is $\mu \gtrsim {1}/{(1+ (\kappa W)^{\frac{1}{L}})}$, where $\kappa= k_r/(2 k_f f_1\chi)$ and $W = f_0/{f_1}$.
    The shaded region indicates the error-rate window for information maintenance at \(\kappa=5\times10^2\).
    The corresponding numerical accuracy landscape $\acrcy(L,\mu)$ is shown as a heat map in Fig.\,\ref{fig:si-qsm-pi}.}
    \label{fig:qsm-pi}
\end{figure*}

We numerically calculated $x_i$ and $c_{i,j}$ at the steady state in Eq.\,\ref{eq:pi}, and showed the accuracy of replicated information $\acrcy$ defined in Eq.\,\ref{eq:acrcy} in Fig.\,\ref{fig:qsm-pi}(a).

In the fast-dissociation limit ($k_r\to\infty$ with all other parameters fixed), Eq.\,\ref{eq:pi} reduces to the QSM:
In that case, the accuracy $\acrcy$ defined in Eq.\,\ref{eq:acrcy} decreases monotonically with the increase in $\mu$, and it decreases faster as the length of the sequences $L$ is longer (Fig.\,\ref{fig:qsm-pi}(a)). As is well known, the QSM exhibits the upper error threshold for the maintenance of sequence information
~\cite{eigen1971selforganization}, which depends on $L$:
\begin{equation} \label{eq:error_threshold}
    \mu \lesssim 1 - W^{-\frac{1}{L}} \simeq \frac{1}{L} \ln(W),
\end{equation}
where $W$ is the advantage of the master sequence, $W=\frac{f_0}{f_1}$
(Fig.\,\ref{fig:qsm-pi}(b)).

Below we consider the case where the speeds of binding and unbinding of sequences are comparable, and will demonstrate that the product inhibition leads to a reduction in the accuracy of replicated information $\acrcy$. As in Fig.\,\ref{fig:qsm-pi}(a), the accuracy $\acrcy$ for such a case agrees with that for the QSM if the error rate $\mu$ is large; however, there exists the `lower threshold' for $\mu$, below which $\acrcy$ decreases as $\mu$ decreases.

The `lower' error threshold is derived similarly to Eigen's error threshold, as
\begin{equation} \label{eq:anti_threshold}
    \mu \gtrsim {1}/{(1+ (\kappa  W)^{\frac{1}{L}})},
\end{equation}
where $\kappa=\frac{k_r}{2 k_f f_1 \chi}$ and $W = \frac{f_0}{{f_1}}$ (see the derivation in End Matter). For $\kappa W>1$, the lower threshold increases with $L$. The application of this estimate to larger error rates
for longer templates constitutes an extrapolation
(see End Matter).
Note that when $\kappa \to \infty$ the rhs of Eq.\,\ref{eq:anti_threshold} becomes 0, which is consistent with the QSM.

The lower threshold for the error rate $\mu$ exists because a complex of two templates with more correct pairings is more energetically stable and dissociates more slowly, and a template forming a complex cannot start another round of replication by binding a free primer. If the error rate $\mu$ is too small (i.e., $\Delta$ is too large), the dissociation of correctly paired duplexes becomes extremely slow. Equation~\ref{eq:anti_threshold} estimates the loss of
stability of the master-dominated population.
As illustrated in Fig.~\ref{fig:qsm-pi}(a), the accuracy
$\acrcy$ drops sharply toward zero near this threshold,
which thus approximately marks the loss of sequence
information.

Taken together, the error rate capable of maintaining replicated information is bounded by the upper (Eq.\,\ref{eq:error_threshold}; i.e., Eigen's) and lower (Eq.\,\ref{eq:anti_threshold}) thresholds, which decrease and (for $\kappa W>1$) increase monotonically with the template length $L$, respectively. Thus, above a limiting length ($L_* \sim 8$ in Fig.\,\ref{fig:qsm-pi}(b); see End Matter),
sequence information cannot be maintained
at any error rate $\mu$ (equivalently, at any value of the pairing free-energy difference $\Delta$) as in Fig.\,\ref{fig:qsm-pi}(b). Increasing $k_r/(k_f\chi)$ relaxes this limitation in the template length, but the effect is slight.

We next extend the template population model to a kinetic polymerization model to examine whether this limit can be overcome.
We denote a polymer of length $l$ and sequence $s\in\{0,1\}^l$ by
${\rm X}_{(l,s)}$, and a full-length template of length $L$ and sequence
$S$ by ${\rm X}_{(L,S)}$.
A polymer binds to a template to form a complex
${\rm C}_{(l,s),(L,S)}$,
\begin{equation*}
{\rm X}_{(l,s)}+{\rm X}_{(L,S)}
\xrightleftharpoons[k_r(l,s,S)]{k_f(l,s,S)}
{\rm C}_{(l,s),(L,S)},
\end{equation*}
where
$k_f(l,s,S)=k_f f(S)$ and
$k_r(l,s,S)=k_r\exp[-\hat n(l,s,S)\Delta]$,
with $\hat n(l,s,S)$ the number of correct pairs between the polymer and template.

A bound polymer is extended by addition of a monomer
$m\in\{0,1\}$,
\begin{equation*}
{\rm C}_{(l,s),(L,S)}
\xrightleftharpoons[\delta r]{r\nu(l+1,m,S)}
{\rm C}_{(l+1,sm),(L,S)},
\end{equation*}
where $r$ sets the monomer-addition timescale and
$\nu(l+1,m,S)=e^\Delta$ for a correct pair and $1$ otherwise.
Thus, the monomer-addition error rate is
$\mu=1/(1+e^\Delta)$.

To control the initiation of template replication,
we assume that the chemostat supplies free primers
${\rm X}_{(0,\prmr)}$. The externally controlled primer concentration
$x_{0,\prmr}$ sets the replication flux and thereby the self-consistent
dilution rate $\phi$ required to maintain a fixed total polymer
concentration.

The rate equations for the concentration of $x_{(l,s)}$ and $c_{(l,s),(L,S)}$ are described as Eq.\,\ref{eq:model} in the Supplemental Material~\cite{NoteX}. In the fast-polymerization limit ($r\to\infty$ with all other parameters fixed), the kinetic polymerization model reduces to the model introduced above in Eq.\,\ref{eq:pi} (see the Supplemental Material~\cite{NoteX} for the derivation). The relationships among the four models are summarized in a diagram in the Supplemental Material~\cite{NoteX}.

\begin{figure*}
\centering
\includegraphics[width=15.2cm]{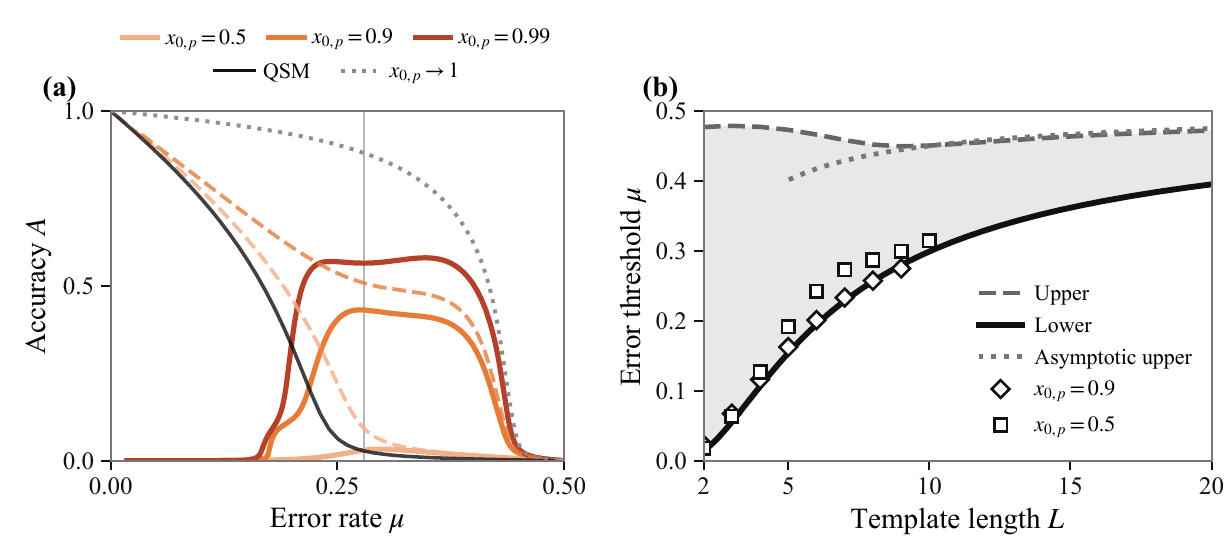}
\caption{
(a) Accuracy of replicated information $\acrcy$ (defined in Eq.\,\ref{eq:acrcy}) as a function of the monomer-addition error rate $\mu$ for $L=9$. The colored solid lines show steady-state results for the kinetic polymerization model (Eq.\,\ref{eq:model}) at $x_{0,\prmr}=0.5$, $0.9$, and $0.99$, with $k_f\chi/r=1$ and $k_r/r=100$. The colored dashed lines show the corresponding results without product inhibition ($k_r\to\infty$) for $x_{0,\prmr}=0.5$ and $0.9$. The solid black line shows the QSM without product inhibition, and the gray dotted line shows the result for the ideal proofreading limit without product inhibition (Eqs.\,\ref{eq:ideal1} and \ref{eq:ideal2}).
The vertical line indicates the lower error threshold estimated for the template population model (Eq.~\ref{eq:anti_threshold}), corresponding to the solid curve in (b) at $L=9$.
(b) Boundaries of the error-rate region for the maintenance of sequence information. The solid line represents the lower threshold estimate for the template population model, as in Fig.\,\ref{fig:qsm-pi}, $\mu \gtrsim {1}/{(1+ ( \kappa W)^{\frac{1}{L}})}$. %
The dashed line denotes an operational upper boundary in the ideal proofreading limit, defined by $\acrcy=0.05$. The dotted line denotes the asymptotic upper boundary in the same ideal proofreading limit, for the maintenance of sequence information, $\mu \lesssim 1/(1+e^{2/L})$. Squares and diamonds indicate the optimal error rate $\mu_*(L)=\arg\max_\mu \acrcy$ in the kinetic polymerization model for $x_{0,p}=0.5$ and 0.9, respectively.
The corresponding numerical accuracy landscapes for $x_{0,\prmr}=0.5$ and $0.9$ are shown as heat maps in Fig.\,\ref{fig:si-poly-pi}.
}
\label{fig:poly-pi}
\end{figure*}

Now, in the kinetic polymerization model (Eq.\,\ref{eq:model}), we calculate the accuracy of replicated information $\acrcy$ using Eq.~\ref{eq:acrcy}, with $x_i^{\rm tot}$ and $\chi$ interpreted as $x_{L,i}^{\rm tot}$ and $\sum_{j\in\{0,1\}^L}x_{L,j}^{\rm tot}$, respectively.
As in the template population model (Fig.\,\ref{fig:qsm-pi}(a)), the accuracy $\acrcy$ in the kinetic polymerization model decreases sharply at low error rates $\mu$
(Fig.\,\ref{fig:poly-pi}(a)).
Proofreading does not directly alter the dissociation rate of completed duplexes, and hence the constraint imposed by product inhibition remains.
Quantitatively, however, the lower threshold shifts,
owing to the reduced concentration of
full-length templates in the kinetic polymerization model.

Notably, increasing the free-primer concentration $x_{0,\prmr}$,
and hence the self-consistent dilution rate $\phi$, increases the
maximum achievable accuracy $\acrcy$
(Fig.\,\ref{fig:poly-pi}(a)). The dilution rate $\phi$ is controlled by changing the free-primer concentration $x_{0,\prmr}$. %

This increase of the accuracy $\acrcy$ is due to the proofreading effects innate to the template-directed polymerization previously reported~\cite{matsubara2023avoidance}. Indeed, in the limit $k_r\to\infty$ the present model reduces to that model (see the derivation in Supplemental Material~\cite{NoteX}). %
Therefore, if $\mu$ is above the lower threshold, $\acrcy$ increases with the dilution rate $\phi$, as it does in the previous model.

Moreover, as discussed in the previous study, the upper error threshold for maintaining sequence information is shifted by changing $\phi$. For large $\phi$, the upper threshold increases with the template length $L$. In the ideal proofreading limit, the upper threshold is obtained analytically as
\begin{equation}
    \mu\lesssim \frac{1}{1+e^{\frac{2}{L}}},
\end{equation}
which approaches $1/2$ with increasing $L$ (derivation in Supplemental Material~\cite{NoteX}).

Since the accuracy decreases sharply toward zero below the optimal
error rate, the latter serves as an approximation of
the lower threshold in the kinetic polymerization model.
These optimal error rates lie close to the lower-threshold
estimate for the template population model (Fig.\,\ref{fig:poly-pi}(b)).
Comparing this asymptotic upper boundary with the lower error threshold, we find that an information-maintaining window exists when $
\ln(\kappa W)>2$,
independently of template length $L$. Thus, the comparison of the two thresholds suggests that, in the ideal proofreading limit, the finite length constraint is removed and the window can persist even for arbitrarily long templates as in Fig.\,\ref{fig:poly-pi}(b).

In summary, product inhibition and Eigen's error catastrophe impose lower and upper bounds, respectively, on the error rate compatible with sequence-information maintenance. Explicit polymerization raises the upper threshold through innate proofreading, allowing an information-maintaining error-rate window even for long templates.

The lower error threshold arises naturally in the template population model because copying fidelity and duplex stability are both thermodynamically governed by $\Delta$. Decoupling these processes requires an additional mechanism (see Fig.\,\ref{fig:si-binding-error}).
In the model with separate interaction parameters $\Delta_{\rm error}$ for copying and $\Delta_{\rm binding}$ for duplex dissociation, high copying accuracy can coexist with efficient product release, relaxing the lower threshold.
Modern replication machinery can reduce the effective
mutation rate through such decoupling
~\cite{sartori2013kinetic}. However, in the prebiotic situation without a sophisticated mechanism, such decoupling is unlikely. Thus, as long as copying fidelity and product release remain coupled through the same molecular-recognition energetics, the lower threshold exists.

The generality of the lower error threshold stems from the thermodynamic coupling between copying fidelity and product release through the same molecular interactions, suggesting relevance across a broad range of template-replication systems. We next discuss how proposed mechanisms for alleviating product inhibition may affect the lower error threshold:

Environmental nonequilibrium conditions can alleviate product inhibition by temporally separating copying and product release. For example, recent experiments have demonstrated nonequilibrium routes to strand separation using pH--freeze--thaw cycles~\cite{attwater2025trinucleotide} and gas-flow-driven oscillations in salt and nucleic-acid concentrations~\cite{ianeselli2019periodic}. In the ideal limit where copying occurs in one phase and all product--template duplexes dissociate in the other, the dynamics reduces to the QSM and the lower error threshold disappears. Whether such complete strand separation was available under prebiotic conditions remains uncertain~\cite{mast2010thermal,leslie2004prebiotic,shapiro2006small}. More generally, environmental cycling should mitigate the lower error threshold by effectively reducing $k_f\chi/k_r$, thereby broadening the information-maintaining region in Fig.\,\ref{fig:poly-pi}.

Strand-displacement mechanisms provide another route to alleviate product inhibition in non-enzymatic template replication~\cite{zhou2019non,tupper2021rolling}. For example, a recent enzyme-free DNA templating system used strand displacement to achieve catalytic turnover with weak product inhibition~\cite{cabello2025information}. However, this does not necessarily eliminate the lower error threshold: more strongly paired intermediates can still be harder to displace or release than mismatched ones. Thus, strand displacement can mitigate product inhibition while retaining a fidelity--turnover trade-off whenever product release remains sequence dependent.

Our results suggest that faithful template replication need not favor maximal molecular recognition. As shown in Fig.\,\ref{fig:qsm-pi}(a), weaker molecular recognition can facilitate information maintenance even without proofreading. For longer templates, the lower error threshold quantifies how far the upper threshold must be raised (Fig.\,\ref{fig:poly-pi}(b)).
Because the pairing free-energy difference $\Delta$ can be tuned by environmental conditions~\cite{prywes2016nonenzymatic} or altered through non-canonical nucleobases~\cite{fang2025nonenzymatic}, early replicators may have operated with weaker molecular recognition. In conclusion, our results suggest a different paradigm for prebiotic replication: rather than relying on increasingly specific molecular recognition to achieve high copying fidelity, early replicators may have benefited from weak molecular recognition, with copying errors compensated for by proofreading mechanisms.

\begin{acknowledgments}
We thank Martin Falk and Ruby Wen for helpful comments on the manuscript.
This research was partially supported by the Simons Foundation (Y.J.M.) and the Novo Nordisk Foundation (grant NNF21OC0065542 to K.K.).
\end{acknowledgments}

\bibliography{ref}

\begin{thebibliography}{35}%
\makeatletter
\providecommand \@ifxundefined [1]{%
 \@ifx{#1\undefined}
}%
\providecommand \@ifnum [1]{%
 \ifnum #1\expandafter \@firstoftwo
 \else \expandafter \@secondoftwo
 \fi
}%
\providecommand \@ifx [1]{%
 \ifx #1\expandafter \@firstoftwo
 \else \expandafter \@secondoftwo
 \fi
}%
\providecommand \natexlab [1]{#1}%
\providecommand \enquote  [1]{``#1''}%
\providecommand \bibnamefont  [1]{#1}%
\providecommand \bibfnamefont [1]{#1}%
\providecommand \citenamefont [1]{#1}%
\providecommand \href@noop [0]{\@secondoftwo}%
\providecommand \href [0]{\begingroup \@sanitize@url \@href}%
\providecommand \@href[1]{\@@startlink{#1}\@@href}%
\providecommand \@@href[1]{\endgroup#1\@@endlink}%
\providecommand \@sanitize@url [0]{\catcode `\\12\catcode `\$12\catcode
  `\&12\catcode `\#12\catcode `\^12\catcode `\_12\catcode `\%12\relax}%
\providecommand \@@startlink[1]{}%
\providecommand \@@endlink[0]{}%
\providecommand \url  [0]{\begingroup\@sanitize@url \@url }%
\providecommand \@url [1]{\endgroup\@href {#1}{\urlprefix }}%
\providecommand \urlprefix  [0]{URL }%
\providecommand \Eprint [0]{\href }%
\providecommand \doibase [0]{https://doi.org/}%
\providecommand \selectlanguage [0]{\@gobble}%
\providecommand \bibinfo  [0]{\@secondoftwo}%
\providecommand \bibfield  [0]{\@secondoftwo}%
\providecommand \translation [1]{[#1]}%
\providecommand \BibitemOpen [0]{}%
\providecommand \bibitemStop [0]{}%
\providecommand \bibitemNoStop [0]{.\EOS\space}%
\providecommand \EOS [0]{\spacefactor3000\relax}%
\providecommand \BibitemShut  [1]{\csname bibitem#1\endcsname}%
\let\auto@bib@innerbib\@empty
\bibitem [{\citenamefont {Andrieux}\ and\ \citenamefont
  {Gaspard}(2008)}]{andrieux2008nonequilibrium}%
  \BibitemOpen
  \bibfield  {author} {\bibinfo {author} {\bibfnamefont {D.}~\bibnamefont
  {Andrieux}}\ and\ \bibinfo {author} {\bibfnamefont {P.}~\bibnamefont
  {Gaspard}},\ }\bibfield  {title} {\bibinfo {title} {Nonequilibrium generation
  of information in copolymerization processes},\ }\href@noop {} {\bibfield
  {journal} {\bibinfo  {journal} {Proc. Natl. Acad. Sci. U.S.A.}\ }\textbf
  {\bibinfo {volume} {105}},\ \bibinfo {pages} {9516} (\bibinfo {year}
  {2008})}\BibitemShut {NoStop}%
\bibitem [{\citenamefont {Genthon}\ \emph {et~al.}(2025)\citenamefont
  {Genthon}, \citenamefont {Modes}, \citenamefont {J{\"u}licher},\ and\
  \citenamefont {Grill}}]{genthon2025nonequilibrium}%
  \BibitemOpen
  \bibfield  {author} {\bibinfo {author} {\bibfnamefont {A.}~\bibnamefont
  {Genthon}}, \bibinfo {author} {\bibfnamefont {C.~D.}\ \bibnamefont {Modes}},
  \bibinfo {author} {\bibfnamefont {F.}~\bibnamefont {J{\"u}licher}},\ and\
  \bibinfo {author} {\bibfnamefont {S.~W.}\ \bibnamefont {Grill}},\ }\bibfield
  {title} {\bibinfo {title} {Nonequilibrium transitions in a template copying
  ensemble},\ }\href {https://doi.org/10.1103/PhysRevLett.134.068402}
  {\bibfield  {journal} {\bibinfo  {journal} {Physical Review Letters}\
  }\textbf {\bibinfo {volume} {134}},\ \bibinfo {pages} {068402} (\bibinfo
  {year} {2025})}\BibitemShut {NoStop}%
\bibitem [{\citenamefont {Eigen}(1971)}]{eigen1971selforganization}%
  \BibitemOpen
  \bibfield  {author} {\bibinfo {author} {\bibfnamefont {M.}~\bibnamefont
  {Eigen}},\ }\bibfield  {title} {\bibinfo {title} {Selforganization of matter
  and the evolution of biological macromolecules},\ }\href@noop {} {\bibfield
  {journal} {\bibinfo  {journal} {Naturwissenschaften}\ }\textbf {\bibinfo
  {volume} {58}},\ \bibinfo {pages} {465} (\bibinfo {year} {1971})}\BibitemShut
  {NoStop}%
\bibitem [{\citenamefont {Eigen}\ \emph {et~al.}(1989)\citenamefont {Eigen},
  \citenamefont {McCaskill},\ and\ \citenamefont
  {Schuster}}]{eigen1989molecular}%
  \BibitemOpen
  \bibfield  {author} {\bibinfo {author} {\bibfnamefont {M.}~\bibnamefont
  {Eigen}}, \bibinfo {author} {\bibfnamefont {J.}~\bibnamefont {McCaskill}},\
  and\ \bibinfo {author} {\bibfnamefont {P.}~\bibnamefont {Schuster}},\
  }\bibfield  {title} {\bibinfo {title} {The molecular quasi-species},\ }in\
  \href {https://doi.org/10.1002/9780470141243.ch4} {\emph {\bibinfo
  {booktitle} {Advances in Chemical Physics}}},\ Vol.~\bibinfo {volume} {75}\
  (\bibinfo  {publisher} {John Wiley \& Sons},\ \bibinfo {year} {1989})\ pp.\
  \bibinfo {pages} {149--263}\BibitemShut {NoStop}%
\bibitem [{\citenamefont {Tupper}\ and\ \citenamefont
  {Higgs}(2021)}]{tupper2021rolling}%
  \BibitemOpen
  \bibfield  {author} {\bibinfo {author} {\bibfnamefont {A.~S.}\ \bibnamefont
  {Tupper}}\ and\ \bibinfo {author} {\bibfnamefont {P.~G.}\ \bibnamefont
  {Higgs}},\ }\bibfield  {title} {\bibinfo {title} {Rolling-circle and
  strand-displacement mechanisms for non-enzymatic {RNA} replication at the
  time of the origin of life},\ }\href@noop {} {\bibfield  {journal} {\bibinfo
  {journal} {Journal of Theoretical Biology}\ }\textbf {\bibinfo {volume}
  {527}},\ \bibinfo {pages} {110822} (\bibinfo {year} {2021})}\BibitemShut
  {NoStop}%
\bibitem [{\citenamefont {Luther}\ \emph {et~al.}(1998)\citenamefont {Luther},
  \citenamefont {Brandsch},\ and\ \citenamefont
  {Von~Kiedrowski}}]{luther1998surface}%
  \BibitemOpen
  \bibfield  {author} {\bibinfo {author} {\bibfnamefont {A.}~\bibnamefont
  {Luther}}, \bibinfo {author} {\bibfnamefont {R.}~\bibnamefont {Brandsch}},\
  and\ \bibinfo {author} {\bibfnamefont {G.}~\bibnamefont {Von~Kiedrowski}},\
  }\bibfield  {title} {\bibinfo {title} {Surface-promoted replication and
  exponential amplification of {DNA} analogues},\ }\href@noop {} {\bibfield
  {journal} {\bibinfo  {journal} {Nature}\ }\textbf {\bibinfo {volume} {396}},\
  \bibinfo {pages} {245} (\bibinfo {year} {1998})}\BibitemShut {NoStop}%
\bibitem [{\citenamefont {Von~Kiedrowski}\ \emph {et~al.}(1991)\citenamefont
  {Von~Kiedrowski}, \citenamefont {Wlotzka}, \citenamefont {Helbing},
  \citenamefont {Matzen},\ and\ \citenamefont {Jordan}}]{von1991parabolic}%
  \BibitemOpen
  \bibfield  {author} {\bibinfo {author} {\bibfnamefont {G.}~\bibnamefont
  {Von~Kiedrowski}}, \bibinfo {author} {\bibfnamefont {B.}~\bibnamefont
  {Wlotzka}}, \bibinfo {author} {\bibfnamefont {J.}~\bibnamefont {Helbing}},
  \bibinfo {author} {\bibfnamefont {M.}~\bibnamefont {Matzen}},\ and\ \bibinfo
  {author} {\bibfnamefont {S.}~\bibnamefont {Jordan}},\ }\bibfield  {title}
  {\bibinfo {title} {Parabolic growth of a self-replicating hexadeoxynucleotide
  bearing a 3'-5'-phosphoamidate linkage},\ }\href@noop {} {\bibfield
  {journal} {\bibinfo  {journal} {Angewandte Chemie International Edition in
  English}\ }\textbf {\bibinfo {volume} {30}},\ \bibinfo {pages} {423}
  (\bibinfo {year} {1991})}\BibitemShut {NoStop}%
\bibitem [{\citenamefont {Eigen}\ and\ \citenamefont
  {Schuster}(1978)}]{Eigen1978TheHypercycle}%
  \BibitemOpen
  \bibfield  {author} {\bibinfo {author} {\bibfnamefont {M.}~\bibnamefont
  {Eigen}}\ and\ \bibinfo {author} {\bibfnamefont {P.}~\bibnamefont
  {Schuster}},\ }\bibfield  {title} {\bibinfo {title} {The hypercycle: A
  principle of natural self-organization. part b: The abstract hypercycle},\
  }\href {https://doi.org/10.1007/BF00420631} {\bibfield  {journal} {\bibinfo
  {journal} {Naturwissenschaften}\ }\textbf {\bibinfo {volume} {65}},\ \bibinfo
  {pages} {7} (\bibinfo {year} {1978})}\BibitemShut {NoStop}%
\bibitem [{\citenamefont {Szathm{\'a}ry}\ and\ \citenamefont
  {Gladkih}(1989)}]{szathmary1989sub}%
  \BibitemOpen
  \bibfield  {author} {\bibinfo {author} {\bibfnamefont {E.}~\bibnamefont
  {Szathm{\'a}ry}}\ and\ \bibinfo {author} {\bibfnamefont {I.}~\bibnamefont
  {Gladkih}},\ }\bibfield  {title} {\bibinfo {title} {Sub-exponential growth
  and coexistence of non-enzymatically replicating templates},\ }\href@noop {}
  {\bibfield  {journal} {\bibinfo  {journal} {Journal of Theoretical Biology}\
  }\textbf {\bibinfo {volume} {138}},\ \bibinfo {pages} {55} (\bibinfo {year}
  {1989})}\BibitemShut {NoStop}%
\bibitem [{\citenamefont {Szathm{\'a}ry}(1991)}]{szathmary1991simple}%
  \BibitemOpen
  \bibfield  {author} {\bibinfo {author} {\bibfnamefont {E.}~\bibnamefont
  {Szathm{\'a}ry}},\ }\bibfield  {title} {\bibinfo {title} {Simple growth laws
  and selection consequences},\ }\href@noop {} {\bibfield  {journal} {\bibinfo
  {journal} {Trends in Ecology \& Evolution}\ }\textbf {\bibinfo {volume}
  {6}},\ \bibinfo {pages} {366} (\bibinfo {year} {1991})}\BibitemShut {NoStop}%
\bibitem [{\citenamefont {Varga}\ and\ \citenamefont
  {Szathm{\'a}ry}(1997)}]{varga1997extremum}%
  \BibitemOpen
  \bibfield  {author} {\bibinfo {author} {\bibfnamefont {Z.}~\bibnamefont
  {Varga}}\ and\ \bibinfo {author} {\bibfnamefont {E.}~\bibnamefont
  {Szathm{\'a}ry}},\ }\bibfield  {title} {\bibinfo {title} {An extremum
  principle for parabolic competition},\ }\href@noop {} {\bibfield  {journal}
  {\bibinfo  {journal} {Bull. Math. Biol}\ }\textbf {\bibinfo {volume} {59}},\
  \bibinfo {pages} {1145} (\bibinfo {year} {1997})}\BibitemShut {NoStop}%
\bibitem [{\citenamefont {Von~Kiedrowski}\ and\ \citenamefont
  {Szathm{\'a}ry}(2001)}]{von2001selection}%
  \BibitemOpen
  \bibfield  {author} {\bibinfo {author} {\bibfnamefont {G.}~\bibnamefont
  {Von~Kiedrowski}}\ and\ \bibinfo {author} {\bibfnamefont {E.}~\bibnamefont
  {Szathm{\'a}ry}},\ }\bibfield  {title} {\bibinfo {title} {Selection versus
  coexistence of parabolic replicators spreading on surfaces},\ }\href@noop {}
  {\bibfield  {journal} {\bibinfo  {journal} {Selection}\ }\textbf {\bibinfo
  {volume} {1}},\ \bibinfo {pages} {173} (\bibinfo {year} {2001})}\BibitemShut
  {NoStop}%
\bibitem [{\citenamefont {Takeuchi}\ and\ \citenamefont
  {Hogeweg}(2012)}]{takeuchi2012reply}%
  \BibitemOpen
  \bibfield  {author} {\bibinfo {author} {\bibfnamefont {N.}~\bibnamefont
  {Takeuchi}}\ and\ \bibinfo {author} {\bibfnamefont {P.}~\bibnamefont
  {Hogeweg}},\ }\bibfield  {title} {\bibinfo {title} {Reply to the commentaries
  on “evolutionary dynamics of {RNA}-like replicator systems: A bioinformatic
  approach to the origin of life”},\ }\href@noop {} {\bibfield  {journal}
  {\bibinfo  {journal} {Physics of Life Reviews}\ }\textbf {\bibinfo {volume}
  {9}},\ \bibinfo {pages} {279} (\bibinfo {year} {2012})}\BibitemShut {NoStop}%
\bibitem [{\citenamefont {Paczk{\'o}}\ \emph {et~al.}(2024)\citenamefont
  {Paczk{\'o}}, \citenamefont {Szathm{\'a}ry},\ and\ \citenamefont
  {Szil{\'a}gyi}}]{paczko2024stochastic}%
  \BibitemOpen
  \bibfield  {author} {\bibinfo {author} {\bibfnamefont {M.}~\bibnamefont
  {Paczk{\'o}}}, \bibinfo {author} {\bibfnamefont {E.}~\bibnamefont
  {Szathm{\'a}ry}},\ and\ \bibinfo {author} {\bibfnamefont {A.}~\bibnamefont
  {Szil{\'a}gyi}},\ }\bibfield  {title} {\bibinfo {title} {Stochastic parabolic
  growth promotes coexistence and a relaxed error threshold in {RNA}-like
  replicator populations},\ }\href@noop {} {\bibfield  {journal} {\bibinfo
  {journal} {Elife}\ }\textbf {\bibinfo {volume} {13}},\ \bibinfo {pages}
  {RP93208} (\bibinfo {year} {2024})}\BibitemShut {NoStop}%
\bibitem [{\citenamefont {Rosenberger}\ \emph {et~al.}(2021)\citenamefont
  {Rosenberger}, \citenamefont {G{\"o}ppel}, \citenamefont {Kudella},
  \citenamefont {Braun}, \citenamefont {Gerland},\ and\ \citenamefont
  {Altaner}}]{rosenberger2021self}%
  \BibitemOpen
  \bibfield  {author} {\bibinfo {author} {\bibfnamefont {J.~H.}\ \bibnamefont
  {Rosenberger}}, \bibinfo {author} {\bibfnamefont {T.}~\bibnamefont
  {G{\"o}ppel}}, \bibinfo {author} {\bibfnamefont {P.~W.}\ \bibnamefont
  {Kudella}}, \bibinfo {author} {\bibfnamefont {D.}~\bibnamefont {Braun}},
  \bibinfo {author} {\bibfnamefont {U.}~\bibnamefont {Gerland}},\ and\ \bibinfo
  {author} {\bibfnamefont {B.}~\bibnamefont {Altaner}},\ }\bibfield  {title}
  {\bibinfo {title} {Self-assembly of informational polymers by templated
  ligation},\ }\href@noop {} {\bibfield  {journal} {\bibinfo  {journal}
  {Physical Review X}\ }\textbf {\bibinfo {volume} {11}},\ \bibinfo {pages}
  {031055} (\bibinfo {year} {2021})}\BibitemShut {NoStop}%
\bibitem [{\citenamefont {Hopfield}(1974)}]{hopfield1974kinetic}%
  \BibitemOpen
  \bibfield  {author} {\bibinfo {author} {\bibfnamefont {J.~J.}\ \bibnamefont
  {Hopfield}},\ }\bibfield  {title} {\bibinfo {title} {Kinetic proofreading: a
  new mechanism for reducing errors in biosynthetic processes requiring high
  specificity},\ }\href@noop {} {\bibfield  {journal} {\bibinfo  {journal}
  {Proc. Natl. Acad. Sci. U.S.A.}\ }\textbf {\bibinfo {volume} {71}},\ \bibinfo
  {pages} {4135} (\bibinfo {year} {1974})}\BibitemShut {NoStop}%
\bibitem [{\citenamefont {Ouldridge}\ and\ \citenamefont {ten
  Wolde}(2017)}]{ouldridge2017fundamental}%
  \BibitemOpen
  \bibfield  {author} {\bibinfo {author} {\bibfnamefont {T.~E.}\ \bibnamefont
  {Ouldridge}}\ and\ \bibinfo {author} {\bibfnamefont {P.~R.}\ \bibnamefont
  {ten Wolde}},\ }\bibfield  {title} {\bibinfo {title} {Fundamental costs in
  the production and destruction of persistent polymer copies},\ }\href@noop {}
  {\bibfield  {journal} {\bibinfo  {journal} {Phys. Rev. Lett.}\ }\textbf
  {\bibinfo {volume} {118}},\ \bibinfo {pages} {158103} (\bibinfo {year}
  {2017})}\BibitemShut {NoStop}%
\bibitem [{\citenamefont {Poulton}\ \emph {et~al.}(2019)\citenamefont
  {Poulton}, \citenamefont {Ten~Wolde},\ and\ \citenamefont
  {Ouldridge}}]{poulton2019nonequilibrium}%
  \BibitemOpen
  \bibfield  {author} {\bibinfo {author} {\bibfnamefont {J.~M.}\ \bibnamefont
  {Poulton}}, \bibinfo {author} {\bibfnamefont {P.~R.}\ \bibnamefont
  {Ten~Wolde}},\ and\ \bibinfo {author} {\bibfnamefont {T.~E.}\ \bibnamefont
  {Ouldridge}},\ }\bibfield  {title} {\bibinfo {title} {Nonequilibrium
  correlations in minimal dynamical models of polymer copying},\ }\href@noop {}
  {\bibfield  {journal} {\bibinfo  {journal} {Proceedings of the National
  Academy of Sciences}\ }\textbf {\bibinfo {volume} {116}},\ \bibinfo {pages}
  {1946} (\bibinfo {year} {2019})}\BibitemShut {NoStop}%
\bibitem [{\citenamefont {Matsubara}\ \emph {et~al.}(2023)\citenamefont
  {Matsubara}, \citenamefont {Takeuchi},\ and\ \citenamefont
  {Kaneko}}]{matsubara2023avoidance}%
  \BibitemOpen
  \bibfield  {author} {\bibinfo {author} {\bibfnamefont {Y.~J.}\ \bibnamefont
  {Matsubara}}, \bibinfo {author} {\bibfnamefont {N.}~\bibnamefont
  {Takeuchi}},\ and\ \bibinfo {author} {\bibfnamefont {K.}~\bibnamefont
  {Kaneko}},\ }\bibfield  {title} {\bibinfo {title} {Avoidance of error
  catastrophe via proofreading innate to template-directed polymerization},\
  }\href@noop {} {\bibfield  {journal} {\bibinfo  {journal} {Physical Review
  Research}\ }\textbf {\bibinfo {volume} {5}},\ \bibinfo {pages} {013170}
  (\bibinfo {year} {2023})}\BibitemShut {NoStop}%
\bibitem [{\citenamefont {Todisco}\ \emph {et~al.}(2024)\citenamefont
  {Todisco}, \citenamefont {Ding},\ and\ \citenamefont
  {Szostak}}]{todisco2024transient}%
  \BibitemOpen
  \bibfield  {author} {\bibinfo {author} {\bibfnamefont {M.}~\bibnamefont
  {Todisco}}, \bibinfo {author} {\bibfnamefont {D.}~\bibnamefont {Ding}},\ and\
  \bibinfo {author} {\bibfnamefont {J.~W.}\ \bibnamefont {Szostak}},\
  }\bibfield  {title} {\bibinfo {title} {Transient states during the annealing
  of mismatched and bulged oligonucleotides},\ }\href@noop {} {\bibfield
  {journal} {\bibinfo  {journal} {Nucleic Acids Research}\ }\textbf {\bibinfo
  {volume} {52}},\ \bibinfo {pages} {2174} (\bibinfo {year}
  {2024})}\BibitemShut {NoStop}%
\bibitem [{\citenamefont {Tarazona}(1992)}]{tarazona1992error}%
  \BibitemOpen
  \bibfield  {author} {\bibinfo {author} {\bibfnamefont {P.}~\bibnamefont
  {Tarazona}},\ }\bibfield  {title} {\bibinfo {title} {Error thresholds for
  molecular quasispecies as phase transitions: From simple landscapes to
  spin-glass models},\ }\href@noop {} {\bibfield  {journal} {\bibinfo
  {journal} {Phys. Rev. A}\ }\textbf {\bibinfo {volume} {45}},\ \bibinfo
  {pages} {6038} (\bibinfo {year} {1992})}\BibitemShut {NoStop}%
\bibitem [{Not()}]{NoteX}%
  \BibitemOpen
  \href@noop {} {}\bibinfo {note} {See Supplemental Material at the end of this
  manuscript for detailed derivations.}\BibitemShut {Stop}%
\bibitem [{\citenamefont {Sartori}\ and\ \citenamefont
  {Pigolotti}(2013)}]{sartori2013kinetic}%
  \BibitemOpen
  \bibfield  {author} {\bibinfo {author} {\bibfnamefont {P.}~\bibnamefont
  {Sartori}}\ and\ \bibinfo {author} {\bibfnamefont {S.}~\bibnamefont
  {Pigolotti}},\ }\bibfield  {title} {\bibinfo {title} {Kinetic versus
  energetic discrimination in biological copying},\ }\href@noop {} {\bibfield
  {journal} {\bibinfo  {journal} {Phys. Rev. Lett.}\ }\textbf {\bibinfo
  {volume} {110}},\ \bibinfo {pages} {188101} (\bibinfo {year}
  {2013})}\BibitemShut {NoStop}%
\bibitem [{\citenamefont {Attwater}\ \emph {et~al.}(2025)\citenamefont
  {Attwater}, \citenamefont {Augustin}, \citenamefont {Curran}, \citenamefont
  {Kwok}, \citenamefont {Ohlendorf}, \citenamefont {Gianni},\ and\
  \citenamefont {Holliger}}]{attwater2025trinucleotide}%
  \BibitemOpen
  \bibfield  {author} {\bibinfo {author} {\bibfnamefont {J.}~\bibnamefont
  {Attwater}}, \bibinfo {author} {\bibfnamefont {T.~L.}\ \bibnamefont
  {Augustin}}, \bibinfo {author} {\bibfnamefont {J.~F.}\ \bibnamefont
  {Curran}}, \bibinfo {author} {\bibfnamefont {S.~L.}\ \bibnamefont {Kwok}},
  \bibinfo {author} {\bibfnamefont {L.}~\bibnamefont {Ohlendorf}}, \bibinfo
  {author} {\bibfnamefont {E.}~\bibnamefont {Gianni}},\ and\ \bibinfo {author}
  {\bibfnamefont {P.}~\bibnamefont {Holliger}},\ }\bibfield  {title} {\bibinfo
  {title} {Trinucleotide substrates under {pH}--freeze--thaw cycles enable
  open-ended exponential {RNA} replication by a polymerase ribozyme},\
  }\href@noop {} {\bibfield  {journal} {\bibinfo  {journal} {Nature Chemistry}\
  }\textbf {\bibinfo {volume} {17}},\ \bibinfo {pages} {1129} (\bibinfo {year}
  {2025})}\BibitemShut {NoStop}%
\bibitem [{\citenamefont {Ianeselli}\ \emph {et~al.}(2019)\citenamefont
  {Ianeselli}, \citenamefont {Mast},\ and\ \citenamefont
  {Braun}}]{ianeselli2019periodic}%
  \BibitemOpen
  \bibfield  {author} {\bibinfo {author} {\bibfnamefont {A.}~\bibnamefont
  {Ianeselli}}, \bibinfo {author} {\bibfnamefont {C.~B.}\ \bibnamefont
  {Mast}},\ and\ \bibinfo {author} {\bibfnamefont {D.}~\bibnamefont {Braun}},\
  }\bibfield  {title} {\bibinfo {title} {Periodic melting of oligonucleotides
  by oscillating salt concentrations triggered by microscale water cycles
  inside heated rock pores},\ }\href@noop {} {\bibfield  {journal} {\bibinfo
  {journal} {Angewandte Chemie}\ }\textbf {\bibinfo {volume} {131}},\ \bibinfo
  {pages} {13289} (\bibinfo {year} {2019})}\BibitemShut {NoStop}%
\bibitem [{\citenamefont {Mast}\ and\ \citenamefont
  {Braun}(2010)}]{mast2010thermal}%
  \BibitemOpen
  \bibfield  {author} {\bibinfo {author} {\bibfnamefont {C.~B.}\ \bibnamefont
  {Mast}}\ and\ \bibinfo {author} {\bibfnamefont {D.}~\bibnamefont {Braun}},\
  }\bibfield  {title} {\bibinfo {title} {Thermal trap for {DNA} replication},\
  }\href@noop {} {\bibfield  {journal} {\bibinfo  {journal} {Physical review
  letters}\ }\textbf {\bibinfo {volume} {104}},\ \bibinfo {pages} {188102}
  (\bibinfo {year} {2010})}\BibitemShut {NoStop}%
\bibitem [{\citenamefont {Orgel}(2004)}]{leslie2004prebiotic}%
  \BibitemOpen
  \bibfield  {author} {\bibinfo {author} {\bibfnamefont {L.~E.}\ \bibnamefont
  {Orgel}},\ }\bibfield  {title} {\bibinfo {title} {Prebiotic chemistry and the
  origin of the {RNA} world},\ }\href@noop {} {\bibfield  {journal} {\bibinfo
  {journal} {Critical reviews in biochemistry and molecular biology}\ }\textbf
  {\bibinfo {volume} {39}},\ \bibinfo {pages} {99} (\bibinfo {year}
  {2004})}\BibitemShut {NoStop}%
\bibitem [{\citenamefont {Shapiro}(2006)}]{shapiro2006small}%
  \BibitemOpen
  \bibfield  {author} {\bibinfo {author} {\bibfnamefont {R.}~\bibnamefont
  {Shapiro}},\ }\bibfield  {title} {\bibinfo {title} {Small molecule
  interactions were central to the origin of life},\ }\href@noop {} {\bibfield
  {journal} {\bibinfo  {journal} {The Quarterly Review of Biology}\ }\textbf
  {\bibinfo {volume} {81}},\ \bibinfo {pages} {105} (\bibinfo {year}
  {2006})}\BibitemShut {NoStop}%
\bibitem [{\citenamefont {Zhou}\ \emph {et~al.}(2019)\citenamefont {Zhou},
  \citenamefont {Kim}, \citenamefont {Ho}, \citenamefont {O'Flaherty},
  \citenamefont {Giurgiu}, \citenamefont {Wright},\ and\ \citenamefont
  {Szostak}}]{zhou2019non}%
  \BibitemOpen
  \bibfield  {author} {\bibinfo {author} {\bibfnamefont {L.}~\bibnamefont
  {Zhou}}, \bibinfo {author} {\bibfnamefont {S.~C.}\ \bibnamefont {Kim}},
  \bibinfo {author} {\bibfnamefont {K.~H.}\ \bibnamefont {Ho}}, \bibinfo
  {author} {\bibfnamefont {D.~K.}\ \bibnamefont {O'Flaherty}}, \bibinfo
  {author} {\bibfnamefont {C.}~\bibnamefont {Giurgiu}}, \bibinfo {author}
  {\bibfnamefont {T.~H.}\ \bibnamefont {Wright}},\ and\ \bibinfo {author}
  {\bibfnamefont {J.~W.}\ \bibnamefont {Szostak}},\ }\bibfield  {title}
  {\bibinfo {title} {Non-enzymatic primer extension with strand displacement},\
  }\href@noop {} {\bibfield  {journal} {\bibinfo  {journal} {eLife}\ }\textbf
  {\bibinfo {volume} {8}},\ \bibinfo {pages} {e51888} (\bibinfo {year}
  {2019})}\BibitemShut {NoStop}%
\bibitem [{\citenamefont {Cabello-Garcia}\ \emph {et~al.}(2025)\citenamefont
  {Cabello-Garcia}, \citenamefont {Mukherjee}, \citenamefont {Bae},
  \citenamefont {Stan},\ and\ \citenamefont
  {Ouldridge}}]{cabello2025information}%
  \BibitemOpen
  \bibfield  {author} {\bibinfo {author} {\bibfnamefont {J.}~\bibnamefont
  {Cabello-Garcia}}, \bibinfo {author} {\bibfnamefont {R.}~\bibnamefont
  {Mukherjee}}, \bibinfo {author} {\bibfnamefont {W.}~\bibnamefont {Bae}},
  \bibinfo {author} {\bibfnamefont {G.-B.~V.}\ \bibnamefont {Stan}},\ and\
  \bibinfo {author} {\bibfnamefont {T.~E.}\ \bibnamefont {Ouldridge}},\
  }\bibfield  {title} {\bibinfo {title} {Information propagation through
  enzyme-free catalytic templating of {DNA} dimerization with weak product
  inhibition},\ }\href@noop {} {\bibfield  {journal} {\bibinfo  {journal}
  {Nature Chemistry}\ }\textbf {\bibinfo {volume} {17}},\ \bibinfo {pages}
  {1179} (\bibinfo {year} {2025})}\BibitemShut {NoStop}%
\bibitem [{\citenamefont {Prywes}\ \emph {et~al.}(2016)\citenamefont {Prywes},
  \citenamefont {Blain}, \citenamefont {Del~Frate},\ and\ \citenamefont
  {Szostak}}]{prywes2016nonenzymatic}%
  \BibitemOpen
  \bibfield  {author} {\bibinfo {author} {\bibfnamefont {N.}~\bibnamefont
  {Prywes}}, \bibinfo {author} {\bibfnamefont {J.~C.}\ \bibnamefont {Blain}},
  \bibinfo {author} {\bibfnamefont {F.}~\bibnamefont {Del~Frate}},\ and\
  \bibinfo {author} {\bibfnamefont {J.~W.}\ \bibnamefont {Szostak}},\
  }\bibfield  {title} {\bibinfo {title} {Nonenzymatic copying of {RNA}
  templates containing all four letters is catalyzed by activated
  oligonucleotides},\ }\href@noop {} {\bibfield  {journal} {\bibinfo  {journal}
  {eLife}\ }\textbf {\bibinfo {volume} {5}},\ \bibinfo {pages} {e17756}
  (\bibinfo {year} {2016})}\BibitemShut {NoStop}%
\bibitem [{\citenamefont {Fang}\ \emph {et~al.}(2025)\citenamefont {Fang},
  \citenamefont {Jia}, \citenamefont {Xing},\ and\ \citenamefont
  {Szostak}}]{fang2025nonenzymatic}%
  \BibitemOpen
  \bibfield  {author} {\bibinfo {author} {\bibfnamefont {Z.}~\bibnamefont
  {Fang}}, \bibinfo {author} {\bibfnamefont {X.}~\bibnamefont {Jia}}, \bibinfo
  {author} {\bibfnamefont {Y.}~\bibnamefont {Xing}},\ and\ \bibinfo {author}
  {\bibfnamefont {J.~W.}\ \bibnamefont {Szostak}},\ }\bibfield  {title}
  {\bibinfo {title} {Nonenzymatic {RNA} copying with a potentially primordial
  genetic alphabet},\ }\href@noop {} {\bibfield  {journal} {\bibinfo  {journal}
  {Proceedings of the National Academy of Sciences}\ }\textbf {\bibinfo
  {volume} {122}},\ \bibinfo {pages} {e2505720122} (\bibinfo {year}
  {2025})}\BibitemShut {NoStop}%
\bibitem [{\citenamefont {Murugan}\ \emph {et~al.}(2012)\citenamefont
  {Murugan}, \citenamefont {Huse},\ and\ \citenamefont
  {Leibler}}]{murugan2012speed}%
  \BibitemOpen
  \bibfield  {author} {\bibinfo {author} {\bibfnamefont {A.}~\bibnamefont
  {Murugan}}, \bibinfo {author} {\bibfnamefont {D.~A.}\ \bibnamefont {Huse}},\
  and\ \bibinfo {author} {\bibfnamefont {S.}~\bibnamefont {Leibler}},\
  }\bibfield  {title} {\bibinfo {title} {Speed, dissipation, and error in
  kinetic proofreading},\ }\href@noop {} {\bibfield  {journal} {\bibinfo
  {journal} {Proc. Natl. Acad. Sci. U.S.A.}\ }\textbf {\bibinfo {volume}
  {109}},\ \bibinfo {pages} {12034} (\bibinfo {year} {2012})}\BibitemShut
  {NoStop}%
\bibitem [{\citenamefont {Rao}\ and\ \citenamefont
  {Esposito}(2016)}]{rao2016nonequilibrium}%
  \BibitemOpen
  \bibfield  {author} {\bibinfo {author} {\bibfnamefont {R.}~\bibnamefont
  {Rao}}\ and\ \bibinfo {author} {\bibfnamefont {M.}~\bibnamefont {Esposito}},\
  }\bibfield  {title} {\bibinfo {title} {Nonequilibrium thermodynamics of
  chemical reaction networks: Wisdom from stochastic thermodynamics},\
  }\href@noop {} {\bibfield  {journal} {\bibinfo  {journal} {Physical Review
  X}\ }\textbf {\bibinfo {volume} {6}},\ \bibinfo {pages} {041064} (\bibinfo
  {year} {2016})}\BibitemShut {NoStop}%
\bibitem [{\citenamefont {Press}\ \emph {et~al.}(2007)\citenamefont {Press},
  \citenamefont {Teukolsky}, \citenamefont {Vetterling},\ and\ \citenamefont
  {Flannery}}]{PressNUMERICALEdition}%
  \BibitemOpen
  \bibfield  {author} {\bibinfo {author} {\bibfnamefont {W.~H.}\ \bibnamefont
  {Press}}, \bibinfo {author} {\bibfnamefont {S.~A.}\ \bibnamefont
  {Teukolsky}}, \bibinfo {author} {\bibfnamefont {W.~T.}\ \bibnamefont
  {Vetterling}},\ and\ \bibinfo {author} {\bibfnamefont {B.~P.}\ \bibnamefont
  {Flannery}},\ }\href@noop {} {\emph {\bibinfo {title} {{Numerical Recipes:
  The Art of Scientific Computing}}}},\ \bibinfo {edition} {3rd}\ ed.\
  (\bibinfo  {publisher} {Cambridge University Press},\ \bibinfo {address}
  {Cambridge},\ \bibinfo {year} {2007})\BibitemShut {NoStop}%
\end{thebibliography}%

\appendix

\section*{End Matter}

\subsection*{Relation between binding energetics and copying error}

We assume monomer joining to occur in two steps: rapid reversible binding of a monomer to the
corresponding template site, followed by
irreversible covalent bond formation. Near equilibrium, the ratio of
correct to incorrect pairing is determined by the Boltzmann factor
$e^{\Delta}$, where the inverse temperature is set to unity.
Accordingly,
\begin{equation}
\mu = \frac{1}{1+e^{\Delta}}.
\end{equation}
This corresponds to the minimum error rate achievable by the one-step
discrimination mechanism considered here
\cite{hopfield1974kinetic,murugan2012speed}.

\subsection*{Thermodynamic consistency of the template population model}

When the backward reaction is included ($\delta\neq0$), the closed
reaction system satisfies local detailed balance
\cite{rao2016nonequilibrium}. At thermal equilibrium,

\begin{equation}
x_i^*
=
\frac{\omega_{i,j}\hat{k}_r(i,j)}{\delta\hat{k}_f(j)}
=
\frac{k_p k_r}{k_f\delta}
(1+e^\Delta)^{-L}.
\end{equation}

Thus, $x_i^*$ is independent of sequence $i$, and the equilibrium
system has no intrinsic bias toward a particular product sequence
\cite{ouldridge2017fundamental}.

\subsection*{Derivation of the lower error threshold}
\label{app:lower}

Now, we estimate the lower threshold for $\mu$ to keep $\acrcy \sim 1$, as well as the upper threshold.
First, we assume that the error rate $\mu$ is small (i.e., $\Delta$ is large), and that the population is dominated by the master sequence ($x_0^{tot}\sim\chi$), so that $\acrcy\sim1$. We derive the threshold at which this state loses stability. Next, we assume the binding and unbinding reactions progress faster so that all of the sequences satisfy the partial equilibrium condition
\begin{equation}
    k_r e^{- \Delta (L - h_{ij})} c_{i,j} = k_f f(j) x_i x_j,
\end{equation}
for simplicity. Since $x_0\gg x_i$ ($i\neq 0$), $c_{0,i}\gg c_{j,i}$ and $c_{i,0}\gg c_{i,j}$ ($j\neq 0$), as $c_{i,j}\propto x_ix_j$.
Then, using the conservation law $x_0^{tot} \sim x_0 + 2 c_{0,0}$, $x_0$ is solved as
\begin{equation}
    x_0 \simeq \frac{\sqrt{1 + 4 \tilde{K} x^{tot}_0}-1}{2 \tilde K} \sim \sqrt{\tilde{K}^{-1} x_0^{tot} },
\end{equation}
 where $\tilde{K} = \frac{2k_f f_0}{k_r e^{-\Delta L}}$. Here, we used $1 \ll 4 \tilde K x_0^{tot}$. Recalling $x_i^{tot} \sim x_i + c_{i,0} + c_{0,i} $, it follows that, for $i \neq 0$
 \begin{equation}
 \begin{aligned}
    x_i \simeq& \frac{x_i^{tot}}{1 + \bigl(f(0)+f(i)\bigr) x_0 \frac{k_f}{k_r} e^{\Delta (L-h_{i0})} } \\
    =& \frac{x_i^{tot}}{1 + \epsilon^{-1} } \sim \begin{cases}
        \epsilon x_i^{tot} & (h_{i0} < \frac{L}{2})\\
        x_i^{tot} & (h_{i0} > \frac{L}{2})
    \end{cases}
 \end{aligned}
 \end{equation}
 where $\epsilon^{-1} = \bigl(f(0)+f(i)\bigr)x_0\frac{k_f}{k_r}e^{\Delta(L-h_{i0})} \sim \bigl(f(0)+f(i)\bigr)\sqrt{\frac{x_0^{tot}k_f}{2f(0)k_r}}e^{\Delta(\frac{L}{2}-h_{i0})}$; $1 \gg \epsilon$ if $h_{i0}<\frac{L}{2}$, and $1 \ll \epsilon$ if $h_{i0}>\frac{L}{2}$, as $\Delta$ is large.
Thus, neglecting mutations, Eq.\,\ref{eq:pi} becomes
\begin{equation} \label{eq:derivation}
	\begin{aligned}
	    \dot{x}_0^{tot} =& k_p\tilde{f}(0) \sqrt{x_0^{tot}} - \phi x_0^{tot}, \\
        \dot{x}_i^{tot} =& k_p\epsilon f_1 x_i^{tot} - \phi x_i^{tot} \quad (0< h_{i0} < \frac{L}{2}), \\
        \dot{x}_i^{tot} =& k_pf_1 x_i^{tot} - \phi x_i^{tot} \quad (\frac{L}{2} < h_{i0}),
    \end{aligned}
\end{equation}
where $\tilde{f}(0) =  \sqrt{ f_0 \frac{k_r}{2 k_f } e^{-L\Delta}}$.
From the above expression, $\phi \sim \frac{k_p \tilde f(0)}{\sqrt{x_0^{tot}}} \sim k_p \sqrt {\frac{f_0 k_r}{2 k_f \chi} e ^ {-L \Delta}}$ at the master-dominated fixed point. The condition for its stability is
\begin{equation}
     \sqrt{  \frac{f_0 k_r}{2 k_f \chi }e^{-L\Delta}} \gtrsim f_1.
\end{equation}
If this condition is not met, the master-dominated fixed point becomes unstable in the approximate dynamics of Eq.\,\ref{eq:derivation}, since rare mutants with $h_{i0}>L/2$ have a positive net growth rate, $k_pf_1-\phi>0$.
Therefore, using $\mu = \frac{1}{1+e^\Delta}$, the `lower' error threshold is derived similarly to Eigen's error threshold
\begin{equation}
    \mu \gtrsim {1}/{(1+ (\kappa  W)^{\frac{1}{L}})},
\end{equation}
where $\kappa=\frac{k_r}{2 k_f f_1 \chi}$ and $W = \frac{f_0}{{f_1}}$. For $\kappa W>1$, the lower threshold increases with $L$.

Along the estimated lower threshold,
$L\Delta=\ln(\kappa W)$, independently of $L$.
For a master-dominated population, this gives
$\tilde{K}x_0^{\rm tot}\simeq\tilde{K}\chi=W^2$.
Thus, the strong-binding approximation does not
deteriorate with increasing template length.
In addition, since the lower threshold exists even
in the absence of copying errors, the estimate
remains relevant at large monomer-addition error rates
when proofreading suppresses the effective error rate.

\subsection*{Limiting template length}

The limiting template length $L_*$ at which the Eigen and lower-error
thresholds cross is determined by
\begin{equation}
(\kappa W)^{1/L_*}
\left(W^{1/L_*}-1\right)=1.
\end{equation}

Using $1-W^{-1/L}\simeq\ln W/L$ for large $L$ gives
\begin{equation}
L_*
\simeq
\frac{\ln(\kappa W)}
{\mathcal{W}\!\left[\ln(\kappa W)/\ln W\right]},
\end{equation}
where $\mathcal{W}$ denotes the Lambert $W$ function.

\clearpage
\onecolumngrid
\setcounter{equation}{0}
\def\theequation{S\arabic{equation}}
\setcounter{figure}{0}
\def\thefigure{S\arabic{figure}}
\appendix

\section{Detailed calculation for the template population model}

In the main text, we derived the steady-state concentrations of Eq.\,\ref{eq:pi} numerically by Newton's method~\cite{PressNUMERICALEdition}. To solve the equations, we first reduced the number of variables from $2^L + 2^{2L}$ to $L+1$ and then derived the Jacobian matrix.

First, in the fast-dissociation limit ($k_r\to\infty$ with all other parameters fixed), Eq.\,\ref{eq:pi} reduces to the quasispecies model:
we represent the total concentration of the template $i$ as $x_i^{tot}$, where $x_i^{tot} = x_i + \sum_j (c_{i,j}+c_{j,i})$. The rate equation for this concentration is
\begin{equation}
    \begin{aligned}
        \dot{x}_i^{tot} =& \frac{d}{dt}\Bigl(x_i + \sum_j (c_{i,j}+c_{j,i})\Bigr),\\
        =& \sum_j \omega_{i,j} x_j - \phi x_i^{tot}.
    \end{aligned}
    \label{eq:pi2}
\end{equation}
In this limit, duplex occupancy vanishes and $x_i \to x_i^{tot}$. Then, Eq.\,\ref{eq:pi2} is replaced by
\begin{equation}
        \dot{x}_i^{tot} = \sum_j \omega_{i,j} x_j^{tot} - \phi x_i^{tot},
\end{equation}
where $\omega_{i,j} = k_p f(j) \mu^{h_{i,j}}(1-\mu)^{L-h_{i,j}}$.
In that case, the accuracy $\acrcy$ defined in Eq.\,\ref{eq:acrcy} decreases monotonically with the increase in $\mu$, and it decreases faster as the length of templates $L$ is longer (Fig.\,\ref{fig:qsm-pi}(a)). As is well known, the upper error threshold for maintaining sequence information exists~\cite{eigen1971selforganization}, which depends on $L$:
\begin{equation}
    \mu \lesssim 1-W^{-\frac{1}{L}} \approx \ln(W)/L, %
\end{equation}
where $W$ is the advantage of the master sequence, $W=\frac{f_0}{f_1}$.

The original rate equation:
\begin{equation} \label{eq:si-rate_eq}
        \dot{x}_i^{tot} = \sum_j \omega_{i,j} x_j - \phi x_i^{tot},
\end{equation}
where $\phi = \frac{1}{\chi}\sum_{k,j} \omega_{k,j} x_j$.
We define a class of sequences with the same Hamming distance from the master sequence:
\begin{equation}
    \mathcal{C}_k = \{ i \in \{0,1 \}^L : h_{0i} = k\}.
\end{equation}
The free-strand concentration and total strand concentration (free plus bound) in class $\mathcal{C}_k$ are defined as
\begin{equation}
    \tilde{x}_k = \sum_{i\in \mathcal{C}_k} x_i, \qquad \tilde{x}_k^{tot} = \sum_{i\in \mathcal{C}_k} x_i^{tot}.
\end{equation}
Using this, Eq.\,\ref{eq:si-rate_eq} becomes
\begin{equation}
        \dot{\tilde{x}}_i^{tot} = \sum_j \tilde{\omega}_{i,j} \tilde{x}_j - \phi \tilde{x}_i^{tot},
\end{equation}
where $\phi = \frac{1}{\chi}\sum_{j,k} \tilde{\omega}_{k,j} \tilde{x}_j$, and
\begin{equation}
\begin{aligned}
    \tilde{\omega}_{i,j} &= k_p\sum_{k=\max(0,i+j-L)}^{\min(i,j)} {j \choose k} {L-j \choose i-k} (1-\mu)^{L-i-j+2k} \mu^{i+j-2k} \tilde{f}(j), \\
    &= k_p(1-\mu)^L \sum_{k=\max(0,i+j-L)}^{\min(i,j)} {j \choose k} {L-j \choose i-k} ( \frac{\mu}{1-\mu})^{i+j-2k} \tilde{f}(j), \\
    &= k_p (1+e^{-\Delta})^{- L} \sum_{k=\max(0,i+j-L)}^{\min(i,j)} {j \choose k} {L-j \choose i-k} e^{-\Delta (i+j-2k)} \tilde{f}(j),
\end{aligned}
\end{equation}
where $\tilde{f}(j)$ represents the dimensionless relative template efficiency (fitness) of sequences in Hamming class $j$.
Suppose the parental sequence contains $j$ ones and $L-j$ zeros. The product ${j \choose k} {L-j \choose i-k}$ counts the ways to choose the $k$ ones that remain ones and the $i-k$ zeros that change to ones.

Next, we derive the concentrations of free sequences and complexes. From the conservation law,
\begin{equation}
    \tilde{x}_i + \sum_j (\tilde{c}_{i,j} + \tilde{c}_{j,i}) = \tilde{x}^{tot}_i.
\end{equation}
Here, the complex class $\tilde{c}_{i,j}$ is decomposed into subclasses with $i+j-2k$ incorrect pairings.
\begin{equation}
   \tilde{c}_{i,j} = \sum_k \tilde{c}_{i,j}^{(k)}.
\end{equation}
If we assume $\frac{d}{dt} \tilde{c}_{i,j}^{(k)} =0$,
\begin{equation}
{j \choose k} {L-j \choose i-k} \bigl( k_p \mu^{i+j-2k}(1-\mu)^{L-i-j+2k}  +    \frac{k_f }{ {L \choose i} }    \tilde{x}_i \bigr) \tilde{x}_j \tilde{f}(j) =  \bigl( k_r e^{-\Delta (L-i-j+2k)} + \phi \bigr) \tilde{c}_{i,j}^{(k)},
\end{equation}
then,
\begin{equation}
    \phi \tilde c_{i,j} = ( \tilde{\Omega}_{i,j} (\phi) + \tilde{\Omega}^\dagger_{i,j} (\phi) \tilde{x}_i)  \tilde{x}_j \tilde{f}(j),
\end{equation}
where we defined
\begin{equation}
\begin{aligned}
        \tilde{\Omega}_{i,j} (\phi) =& k_p \phi (1+e^{-\Delta})^{- L} \sum_{k=\max(0,i+j-L)}^{\min(i,j)} {j \choose k} {L-j \choose i-k} \frac{  e^{-\Delta (i+j-2k)} }{ k_r e^{-\Delta (L-i-j+2k)}+ \phi }, \\
        \tilde{\Omega}_{i,j}^\dagger (\phi) =& \frac{k_f \phi}{  {L \choose i} }\sum_{k=\max(0,i+j-L)}^{\min(i,j)} {j \choose k} {L-j \choose i-k} \frac{1}{ k_r e^{-\Delta (L-i-j+2k)}+ \phi }.
\end{aligned}
\end{equation}
Note that $\tilde{\Omega}_{i,j} (\phi) /{L \choose i}  =  \tilde{\Omega}_{j,i} (\phi) / {L \choose j}  $, and $\tilde{\Omega}_{i,j}^\dagger (\phi) = \tilde{\Omega}_{j,i}^\dagger (\phi)$, since ${{j \choose k} {L-j \choose i-k}} / {  {L \choose i} } = {{i \choose k} {L-i \choose j-k}}/ {  {L \choose j} } $.
Using the above expressions, the rate equation is
\begin{equation}
\begin{aligned}
        \dot{\tilde{x}}_i^{tot} =& \sum_j  \tilde{\omega}_{i,j} \tilde{x}_j  - \phi ( \tilde{x}_i + \sum_j (\tilde{c}_{i,j} + \tilde{c}_{j,i}) ), \\
        =&  \sum_j  \tilde{\omega}_{i,j} \tilde{x}_j  -  \sum_j \left( \tilde{\Omega}_{i,j} (\phi) \tilde{x}_j \tilde{f}(j) + \tilde{\Omega}_{j,i} (\phi) \tilde{x}_i \tilde{f}(i) + \tilde{\Omega}^\dagger_{i,j} (\phi) \tilde{x}_i \tilde{x}_j ( \tilde{f}(i) +  \tilde{f}(j)) \right) - \phi \tilde{x}_i, \\
        =&  \sum_j \left( \tilde{\omega}_{i,j} - \tilde{\Omega}_{i,j} (\phi) \tilde{f}(j) - \tilde{\Omega}^\dagger_{i,j} (\phi)   ( \tilde{f}(i) +  \tilde{f}(j)) \tilde{x}_i \right) \tilde{x}_j  - \left( \phi + \tilde{f}(i) \sum_j   \tilde{\Omega}_{j,i} (\phi)  \right)  \tilde{x}_i,
\end{aligned}
\end{equation}

Finally, the factors of the Jacobian matrix for $\dot{\tilde{x}}_i^{tot} = F_i(\{ \tilde x\})$, $J_{i,j} = \frac{\partial F_i}{\partial \tilde x_j}$, are derived as
\begin{equation}
    \begin{aligned}
         J_{i,j} =& \tilde{\omega}_{i,j} - \tilde{\Omega}_{i,j} (\phi) \tilde{f}(j) -  \tilde{\Omega}^\dagger_{i,j} (\phi)   ( \tilde{f}(i) + \tilde{f}(j)) \tilde{x}_i  \\
         &-  \sum_l \tilde{\omega}_{l,j} \Biggl[ \sum_k \Bigl(  \frac{d\tilde{\Omega}_{i,k} } {d\phi} (\phi) \tilde{f}(k) + \frac{d\tilde{\Omega}^\dagger_{i,k}}{d \phi} (\phi)   ( \tilde{f}(i) +  \tilde{f}(k)) \tilde{x}_i \Bigr) \tilde{x}_k + \tilde{x}_i + \tilde{f}(i) \tilde{x}_i \sum_k \frac{d\tilde{\Omega}_{k,i} } {d\phi}  (\phi)  \Biggr] \\
        &- \delta_{i,j} \left[ \sum_k \left( \tilde{\Omega}^\dagger_{i,k} (\phi)   ( \tilde{f}(i) +  \tilde{f}(k)) \right) \tilde{x}_k + \phi + \tilde{f}(i) \sum_k   \tilde{\Omega}_{k,i} (\phi)  \right],
    \end{aligned}
\end{equation}
where $\delta_{i,j}$ is the delta function: $\delta_{i,j} = 1 \: (i=j)$ or $0 \: (i\neq j)$, and
\begin{equation}
\begin{aligned}
        \frac{d\tilde{\Omega}_{i,j} } {d\phi} (\phi) =& \frac{\tilde{\Omega}_{i,j}}{\phi} - k_p \phi (1+e^{-\Delta})^{- L}  \sum_{k=\max(0,i+j-L)}^{\min(i,j)} {j \choose k} {L-j \choose i-k} \frac{ e^{-\Delta (i+j-2k)} }{ ( k_r e^{-\Delta (L-i-j+2k)}+ \phi )^2 }, \\
        \frac{d\tilde{\Omega}_{i,j}^\dagger}{d\phi} (\phi) =& \frac{\tilde{\Omega}_{i,j}^\dagger}{\phi}  -\frac{k_f \phi}{  {L \choose j} }\sum_{k=\max(0,i+j-L)}^{\min(i,j)} {i \choose k} {L-i \choose j-k} \frac{1}{  (k_r e^{-\Delta (L-i-j+2k)}+ \phi )^2}.
\end{aligned}
 \end{equation}

Note that if we assume the partial equilibrium of the complex formation (i.e., fast binding and unbinding between a polymer and a template; $k_f\chi, k_r \gg \omega_{i,j}$): $k_f {f}(j) {x}_i {x}_j = k_r e^{-\Delta (L - h_{i,j} )} {c}_{i,j}$, $\tilde{\Omega}_{i,j} (\phi) \simeq 0$, the equation becomes simpler:
\begin{equation}
            \dot{\tilde x}_i^{tot} = \sum_j \left( \tilde{\omega}_{i,j} - \tilde \Omega^\dagger_{i,j} ( \tilde{f}(i) +  \tilde{f}(j)) \tilde{x}_i \right) \tilde{x}_j  - \phi   \tilde{x}_i.
\end{equation}
Further, in the limit $k_r\to\infty$, $\tilde{\Omega}^\dagger_{i,j}(\phi)\to 0$, and the equation reduces to the original quasispecies model.

\begin{figure*}
\centering
\includegraphics[width=7.2cm]{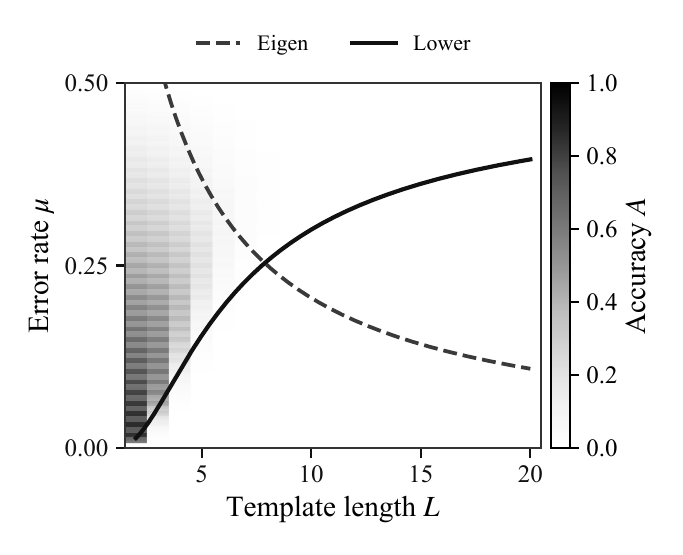}
\caption{
Accuracy landscape for the template population model.
The same $L$-$\mu$ phase diagram as in Fig.\,\ref{fig:qsm-pi}(b) of the main text is shown, with the steady-state accuracy $\acrcy$ represented by the grayscale heat map. The solid line denotes the lower-threshold estimate for the template population model,
$\mu \gtrsim \frac{1}{1+(\kappa W)^{1/L}}$,
arising from product inhibition, whereas the dashed line denotes Eigen’s upper error threshold,
$\mu \lesssim 1-W^{-1/L}$.
Sequence information can be maintained in the region between the two thresholds. Parameters are the same as in Fig.\,\ref{fig:qsm-pi} of the main text: $k_f\chi/k_p = 1$ and $k_r/k_p = 100$.
}
\label{fig:si-qsm-pi}
\end{figure*}

\begin{figure*}
\centering
\includegraphics[width=15.2cm]{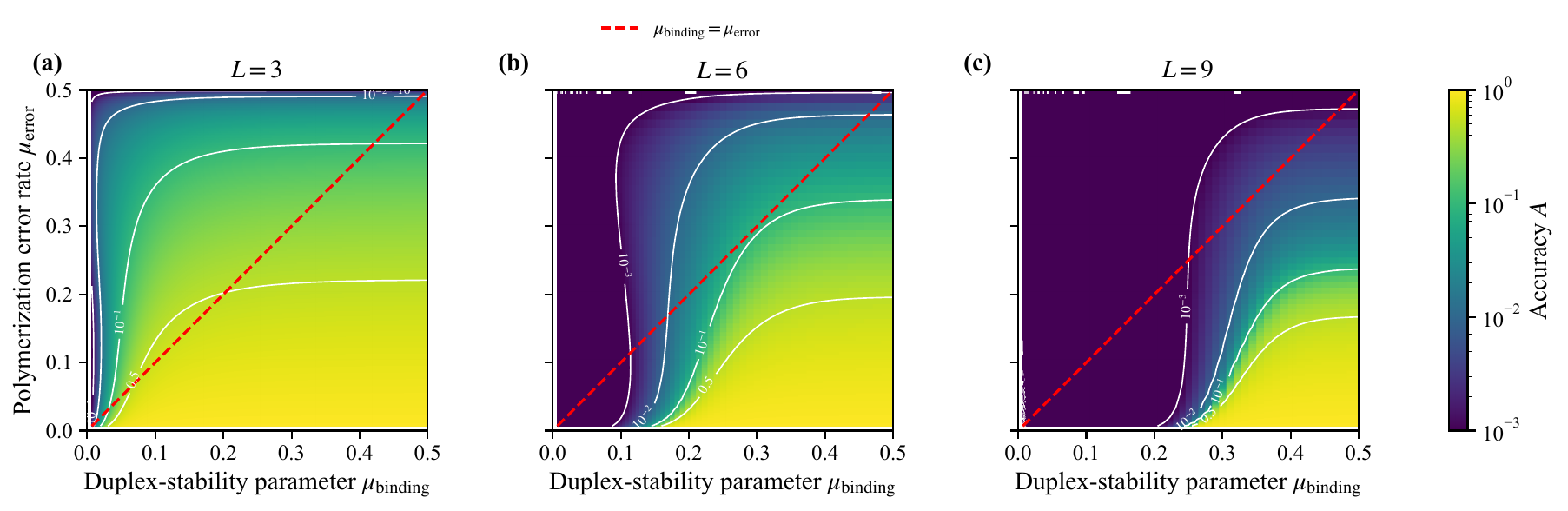}
\caption{{Accuracy landscape of the template population model when copying fidelity and duplex stability are decoupled.}
In the model of Eq.\,\ref{eq:pi}, the single interaction parameter $\Delta$ is separated into $\Delta_{\rm binding}$, which controls duplex dissociation through
$\hat{k}_r(i,j)=k_r \exp\left[-(L-h_{ij})\Delta_{\rm binding}\right]$,
and $\Delta_{\rm error}$, which determines the copying error rate, $\mu_{\rm error}={1}/({1+e^{\Delta_{\rm error}}})$.
For visualization, we define the duplex-stability parameter
$\mu_{\rm binding}={1}/({1+e^{\Delta_{\rm binding}}})$.
The steady-state accuracy $\acrcy$ is shown as a heat map for template lengths (a) $L=3$, (b) $L=6$, and (c) $L=9$, with $k_f\chi/k_p=1$ and $k_r/k_p=100$. White contours indicate constant accuracy $\acrcy=10^{-3},10^{-2},10^{-1}$, and $0.5$. The red dashed line denotes
$\mu_{\rm binding}=\mu_{\rm error}$,
corresponding to the original thermodynamically coupled model; the accuracy along this line gives the curves shown in Fig.\,\ref{fig:qsm-pi}(a).
}
\label{fig:si-binding-error}
\end{figure*}

\section{Detailed description of the kinetic polymerization model}

Assuming the stated boundary conditions and an infinite system size, the concentrations of free polymers and complexes obey the following rate equations. The free-strand balance applies for $1\leq l\leq L$, with free primers maintained externally; the complex balance applies for $0\leq l\leq L$.
\begin{equation}
    \begin{alignedat}{3}
         \dot{x}_{l,s} &= & &- x_{l,s} \sum_{S \in \{0,1\}^L} \hat{k}_f(l,s,S) x_{L,S} + \sum_{S \in \{0,1\}^L} \hat{k}_r(l,s,S) c_{l,s,L,S} - \phi x_{l,s} \\
                & & &+ \delta_{l,L} \sum_{l'=0}^L \sum_{s' \in \{0,1\}^{l'}} (-\hat{k}_f(l',s',s) x_{l',s'} x_{L,s} + \hat{k}_r( l',s',s) c_{ l',s',L,s}), \\
        \dot{c}_{l,s,L,S} &= & & \hat{k}_f(l,s,S) x_{l,s} x_{L,S} - \hat{k}_r(l,s,S) c_{l,s,L,S} + (1-\delta_{l,0}) r \nu(l,m, S) c_{l-1, s^{(1)}, L,S} \\
        & & &- (1-\delta_{l,L}) r (1+e^{\Delta})c_{l,s,L,S} - \phi c_{l,s,L,S}, \\
    \end{alignedat}
    \label{eq:model}
\end{equation}
where $\delta_{i,j}$ is the Kronecker delta function: $\delta_{i,j} = 1$ if $i=j$ or $= 0$ if $i\neq j$, and $s^{(1)}$ represents the sequence in which the right end monomer of the sequence $s$ is deleted. For $l>0$, $m$ is the last monomer of $s$.
Here, the dilution rate $\phi$ is not an independent parameter, but is
determined self-consistently so that the total polymer concentration is
maintained at
\begin{equation}
\chi = x_{0,p}+\sum_{S\in\{0,1\}^L} c_{0,\prmr,L,S}+\sum_{l=1}^L\sum_{s\in\{0,1\}^l}x^{\rm tot}_{l,s},
\end{equation}
where $x_{0,p}$ is the concentration of free primers and
$x^{\rm tot}_{l,s}$ denotes the total concentration of polymers of
length $l$ and sequence $s$, including those bound in complexes.
Accordingly,
\begin{equation}
\phi =
\frac{1}{
\chi-x_{0,p}
}
\displaystyle
\sum_{S\in\{0,1\}^L}
\left[
\hat{k}_f(0,p,S)x_{0,p}x_{L,S}
-\hat{k}_r(0,p,S)c_{0,p,L,S}
\right]
.
\label{eq:phi}
\end{equation}
We set $\chi=1$ as the concentration unit unless otherwise stated.

\begin{figure}
    \centering
    \includegraphics[width=14cm]{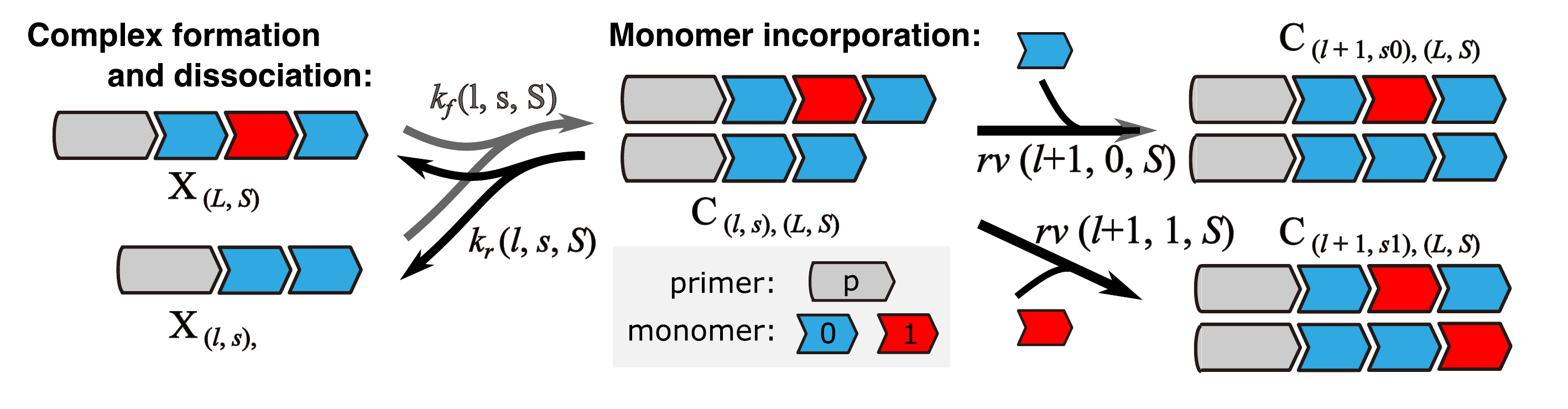}
    \caption{Schematic of the kinetic polymerization model. The left panel represents the binding and unbinding between a polymer and a template. The right panel represents the monomer incorporation. In the figures, we set $l=2$, $s=\text{`00'}$, and $L=3$, $S=\text{`010'}$ as an example.}
    \label{fig:model-poly}
\end{figure}

\begin{figure*}
\centering
\includegraphics[width=15.2cm]{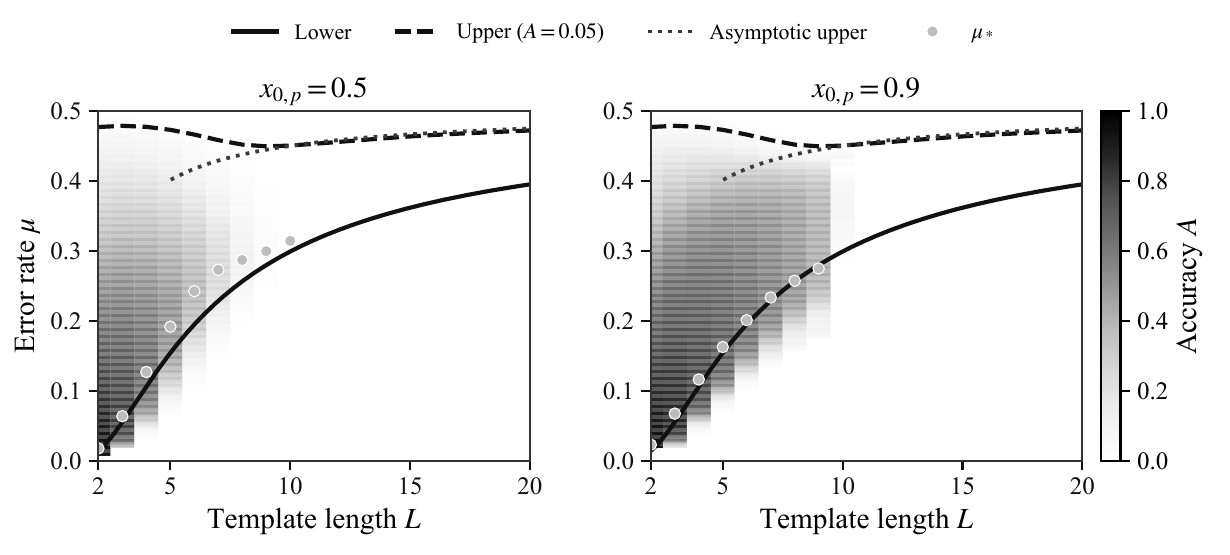}
\caption{
Accuracy landscapes for the kinetic polymerization model.
The same $L$-$\mu$ phase diagrams as in Fig.\,\ref{fig:poly-pi}(b) of the main text are shown, with the steady-state accuracy $\acrcy$ represented by the grayscale heat map, for fixed free-primer concentrations $x_{0,\prmr}=0.5$ (left) and $x_{0,\prmr}=0.9$ (right). The heatmap is shown only up to $L=9$. The solid line denotes the lower error threshold,
$\mu \gtrsim \frac{1}{1+(\kappa W)^{1/L}}$.
The dashed line denotes an operational upper boundary in the ideal proofreading limit, defined by $A=0.05$, while the dotted line denotes the asymptotic upper boundary
$\mu \lesssim \frac{1}{1+e^{2/L}}$.
Gray circles indicate the optimal error rate
$\mu_*(L)=\arg\max_\mu \acrcy$ .
Other parameters are the same as in Fig.\,\ref{fig:poly-pi}(b) of the main text.
}
\label{fig:si-poly-pi}
\end{figure*}

In the fast-polymerization limit ($r\to\infty$ with all other parameters fixed), the rate equation reduces to the model of Eq.\,\ref{eq:pi}. In the fast-dissociation limit ($k_r\to\infty$ with all other parameters fixed), the rate equation reduces to the previous polymerization model of Matsubara \emph{et al.}~\cite{matsubara2023avoidance}, where there is no product-inhibition problem.
A schematic of the relationships among the models is shown below.
\begin{equation*}
\begin{array}{ccc}
\text{Kinetic polymerization model} & \xrightarrow{k_r\to\infty} & \text{Matsubara \emph{et al.} (2023)} \\
\Big\downarrow\mathrlap{\;\scriptstyle r\to\infty} && \Big\downarrow\mathrlap{\;\scriptstyle r\to\infty} \\
\text{Template population model} & \xrightarrow{k_r\to\infty} & \text{Quasispecies model}
\end{array}
\end{equation*}
The kinetic polymerization model reduces to the template population model in the limit $r\to\infty$, to the model of Matsubara \emph{et al.}~\cite{matsubara2023avoidance} in the limit $k_r\to\infty$, and to the quasispecies model by taking both limits as shown above.

\begin{figure*}
\centering
\includegraphics[width=16cm]{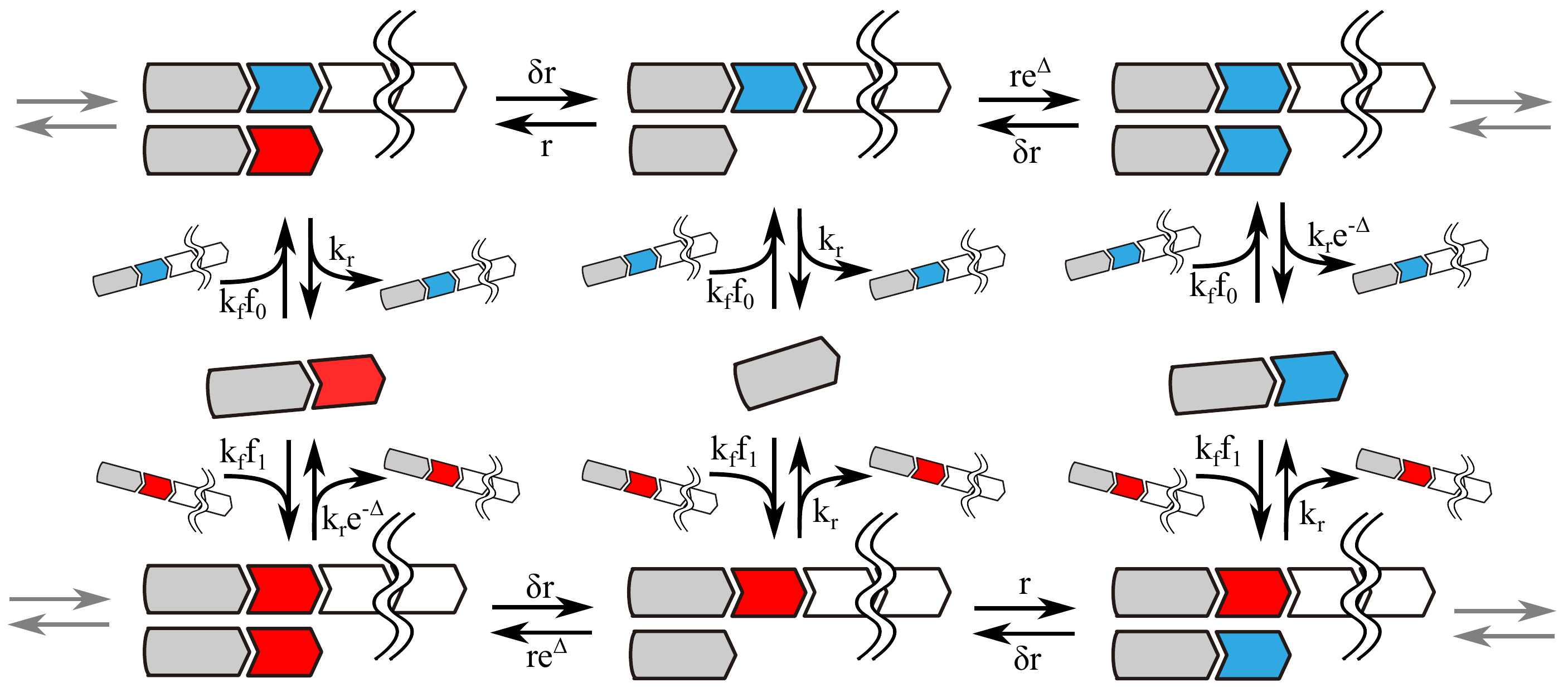}
\caption{The model reaction network up to the addition of one monomer to a primer (represented by gray). Monomer types 0 and 1 are shown in blue and red, respectively, and white tiles denote arbitrary monomers. A free primer binds to a template whose first monomer is `0' (top side) or `1' (bottom side).
}
\label{fig:model_b}
\end{figure*}

\subsection{Reduction of the kinetic polymerization model to the template population model when $r\to\infty$}
First, we show that in the fast-polymerization limit ($r\to\infty$ with all other parameters fixed), Eq.\,\ref{eq:model} reduces to the population dynamics of templates. In this extreme case, a primer that has formed a complex with a template immediately polymerizes into a template; that is, by considering the dominant terms in the steady-state (i.e., $\dot{c}_{l,s,L,S}=0$) in Eq.\,\ref{eq:model}, $c_{l,s,L,S}$ is determined recursively as
\begin{equation}
        c_{0,\prmr,L,S} = \frac{\hat{k}_f(0,\prmr,S) x_{0,\prmr}}{r (1+ e^{\Delta})} x_{L,S}, \quad
        c_{l,s,L,S} = \frac{\nu(l,m,S)}{1+e^{\Delta}}c_{l-1,s',L,S}\quad (1\leq l<L).
\end{equation}
Then, substituting these expressions into the rate equations for templates $x_{L,i}$ and $c_{L,i,L,j}$ leads to Eq.\,\ref{eq:pi} in the main text:
\begin{equation}
    \begin{aligned}
        \dot{x}_{L,i} &=& - \hat{r}(i) x_{L,i} + \sum_j k_r e^{-\Delta (L-h_{i,j})} (c_{L,i,L,j}+c_{L,j,L,i} ) - k_f x_{L,i} \sum_j (f(i) + f(j) ) x_{L,j} &- \phi x_{L,i}, \\
        \dot{c}_{L,i,L,j} &=& \mu^{h_{i,j}}(1-\mu)^{L-h_{i,j}} \hat{r}(j) x_{L,j} - k_r e^{-\Delta (L-h_{i,j})} c_{L,i,L,j} + k_f f(j) x_{L,i} x_{L,j} &- \phi c_{L,i,L,j},
    \end{aligned}
\end{equation}
where $\mu$ is the error rate at each bit $\mu=\frac{1}{1+e^\Delta}$, $h_{i,j}$ is the Hamming distance between sequences $i$ and $j$, and $\hat{r}(i)$ is the effective replication rate of the template with the sequence $i$, $\hat{r}(i) = \hat{k}_f(0,\prmr,i) x_{0,\prmr}$.

\subsection{Reduction to the previous model in Matsubara et al. when $k_r\to\infty$}
Using the total concentration of a polymer with sequence $s$, $x_{l,s}^{tot}$, the rate equation Eq.\ref{eq:model} is represented as
\begin{equation}
    \begin{aligned}
        \dot{x}_{l,s}^{tot} &= \frac{d}{dt}\Bigl(x_{l,s} + \sum_{S \in \{0,1\}^L} c_{l,s,L,S} + \delta_{l,L} \sum_{l'=0}^L \sum_{s' \in \{0,1\}^{l'}} c_{l',s',l,s}  \Bigr) \\
        &= r \sum_{S \in \{0,1\}^L} \nu(l,m,S) c_{l-1,s',L,S} - (1-\delta_{l,L}) r (1+e^{\Delta}) \sum_{S \in \{0,1\}^L} c_{l,s,L,S} - \phi x_{l,s}^{tot}, \\
    \end{aligned}
\end{equation}
where $\delta_{i,j}$ is the delta function, and $c_{l,s,L,S}$ is determined in the steady state from the relations
\begin{equation}
\bigl(\hat{k}_r(l,s,S) + \phi\bigr)c_{l,s,L,S} = \hat{k}_f(l,s,S) x_{l,s} x_{L,S},
\end{equation}
if we assume $r \ll k_f\chi, k_r$.
In the limit $k_r\to\infty$, we neglect $\phi$ relative to $\hat{k}_r(l,s,S)$, and $x_{l,s}^{tot}\sim x_{l,s}$. In that case, the rate equations reduce to
\begin{equation}
    \dot{x}^{tot}_{l,s} = x^{tot}_{l-1,s'} \sum_{S \in \{0,1\}^L} r(l-1,s',m,S) x^{tot}_{L,S} - (1-\delta_{l,L}) x^{tot}_{l,s} \sum_{S \in \{0,1\}^L} ( r(l,s,0,S) + r(l,s,1,S) ) x^{tot}_{L,S} - \phi x_{l,s}^{tot},
    \label{eq:reduced}
\end{equation}
where
\begin{equation}
    r(l-1,s',m,S) = r k_f \frac{f(S) \nu(l,m, S)}{\hat{k}_r(l-1,s',S)},
\end{equation}
which is the same as the previous model in Matsubara et al.~\cite{matsubara2023avoidance}.

\section{Calculation for the kinetic polymerization model without approximation}
We computed the steady state of Eq.\,\ref{eq:model} using the same procedure as for Eq.\,\ref{eq:pi}. We first reduced the equations for $x_{l,s}$ and $c_{l,s,L,S}$ (with $2^{2L+1}+2^L-2$ variables) to equations for $x_{l,s}$ alone (with $2^{L+1}-2$ variables) and then derived the Jacobian matrix.

From the condition $\dot{c}_{l,s,L,S} = 0$,
\begin{equation}
    \hat{k}_f(l,s,S) x_{l,s} x_{L,S} - \hat{k}_r(l,s,S) c_{l,s,L,S} + (1-\delta_{l,0}) r \nu(l,m, S) c_{l-1, s', L, S} - (1-\delta_{l,L}) r (1+e^{\Delta})c_{l,s,L,S} - \phi c_{l,s,L,S} = 0, \\
\end{equation}
\begin{equation}
       c_{l,s,L,S} = \frac{\hat{k}_f(l,s,S) x_{l,s} x_{L,S} + (1-\delta_{l,0}) r \nu(l,m, S) c_{l-1, s', L,S} }{(1-\delta_{l,L}) r (1+e^{\Delta}) + \phi + \hat{k}_r(l,s,S)}.
\end{equation}
Using the above recursively,
\begin{equation} \label{eq:c_conc}
        c_{l,s,L,S} = {k_f f(S) x_{L,S}} \sum_{i=0}^l x_{l-i,s^{(i)}} \frac{ \prod_{j=1}^{i} \Bigl[ r \nu(l +1 - j,m_{l+1-j}, S) \Bigr]}{  \prod_{j=0}^{i} \Bigl[ (1-\delta_{l-j,L})r (1+e^{\Delta}) + \phi + \hat{k}_r(l-j,s^{(j)},S) \Bigr] },
\end{equation}
where $m_i$ is the $i$-th bit of $s$, and $s^{(j)}$ is the sequence obtained by removing the $j$ rightmost bits of $s$.
The concentration balance is
\begin{equation}
    \frac{d}{dt} ( \sum_S c_{0,\prmr,L,S} + \sum_{l \ge 1,s} x^{tot}_{l,s}) = \sum_{S \in \{0,1\}^L} \left( \hat{k}_f(0,\prmr,S) x_{0,\prmr} x_{L,S} - \hat{k}_r(0,\prmr,S) c_{0,\prmr,L,S} \right) - \phi ( \sum_S c_{0,\prmr,L,S} +\sum_{l \ge 1,s} x^{tot}_{l,s}),
\end{equation}
Combining this balance with the concentration identity $\sum_S c_{0,\prmr,L,S} +\sum_{l \ge 1,s} x^{tot}_{l,s} = \chi - x_{0,\prmr}$ gives
\begin{equation}
\begin{aligned}
    \phi =& \frac{\sum_{S \in \{0,1\}^L} ( k_f f(S) x_{0,\prmr} x_{L,S} - k_r c_{0,\prmr,L,S} )}{\chi - x_{0,\prmr}}, \\
    =& \frac{\sum_{S \in \{0,1\}^L} ( k_f f(S) x_{0,\prmr} x_{L,S} - k_r \frac{\hat{k}_f(0,\prmr,S) x_{0,\prmr} x_{L,S} }{r (1+e^{\Delta}) + \phi + \hat{k}_r(0,\prmr,S)} )}{\chi - x_{0,\prmr}}, \\
        =& \frac{k_f x_{0,\prmr}} {\chi - x_{0,\prmr}} ( 1 - \frac{ k_r }{r (1+e^{\Delta}) + \phi + k_r } ) \sum_{S \in \{0,1\}^L} f(S)  x_{L,S} \\
        =& \alpha ( 1 - \frac{k_r}{\beta+\phi} )
\end{aligned}
\end{equation}
where $\alpha = \frac{k_f x_{0,\prmr}} {\chi - x_{0,\prmr}} \sum_{S \in \{0,1\}^L} f(S) x_{L,S}$, and $\beta = r (1+e^{\Delta}) + k_r $. We used Eq.\,\ref{eq:c_conc} with $l=0$. Therefore,
\begin{equation}
        \phi = \frac{1}{2} \left( \alpha - \beta \pm \sqrt{\alpha^2 - 4 \alpha k_r + 2 \alpha \beta + \beta^2} \right)  = \frac{1}{2} \left( \alpha - \beta + \sqrt{ (\alpha-\beta)^2 + 4 \alpha r (1+e^{\Delta})  } \right).
\end{equation}
Here, the sign should be positive since $\phi$ should be 0 when $\alpha = 0$. Note that $\phi$ is the function of $x_{L,S}$ ($S \in \{0,1\}^L$).

Using the conservation law for $1\leq l\leq L$,
\begin{math}
    x_{l,s}^{tot} = x_{l,s} +  \sum_{S \in \{0,1\}^L} c_{l,s,L,S} + \delta_{l,L} \sum_{l'} \sum_{s' \in \{0,1\}^{l'}} c_{l',s',l,s},
\end{math}
\begin{equation}
    \begin{aligned}
        \dot{x}_{l,s}^{tot} =& r \sum_{S \in \{0,1\}^L} \nu(l,m,S) c_{l-1,s',L,S} - (1-\delta_{l,L}) r (1+e^{\Delta}) \sum_{S \in \{0,1\}^L} c_{l,s,L,S} - \phi x_{l,s}^{tot}, \\
        =& r \sum_{S \in \{0,1\}^L} \nu(l,m,S) c_{l-1,s',L,S} - (1-\delta_{l,L})r (1+e^{\Delta}) \sum_{S \in \{0,1\}^L} c_{l,s,L,S} \\
        &\quad {}- \phi \biggl(x_{l,s} +  \sum_{S \in \{0,1\}^L} c_{l,s,L,S} + \delta_{l,L} \sum_{l'=0}^L \sum_{s' \in \{0,1\}^{l'}} c_{l',s',l,s}  \biggr),\\
        =&  \sum_{S \in \{0,1\}^L} \Bigl[ r \nu(l,m,S) c_{l-1,s',L,S} - ( (1-\delta_{l,L})r (1+e^{\Delta}) + \phi ) c_{l,s,L,S} \Bigr] - \delta_{l,L} \phi \sum_{l'=0}^L \sum_{s' \in \{0,1\}^{l'}} c_{l',s',l,s} - \phi x_{l,s} , \\
    \end{aligned}
\end{equation}

Therefore, the factors of the Jacobian matrix for $\dot{x}_{l,s} = \dot{x}_{l,s}^{tot} = F_{l,s}(\{x\})$, $J_{l,s,l',s'} = \frac{\partial F_{l,s}}{\partial x_{l',s'}}$, are
\begin{equation}
\begin{aligned}
     J_{l,s,l',s'}  =&  \sum_{S \in \{0,1\}^L} \Bigl[ r \nu(l,m,S) \frac{\partial c_{l-1,s^{(1)},L,S}} { \partial x_{l',s'}}  - ( (1-\delta_{l,L})r (1+e^{\Delta}) + \phi ) \frac{\partial c_{l,s,L,S}}  { \partial x_{l',s'}} \Bigr] - \delta_{(l,s), (l',s')} \phi \\
     &- \delta_{l,L} \phi \sum_{l''=0}^L \sum_{s'' \in \{0,1\}^{l''}} \frac{\partial c_{l'',s'',l,s} } { \partial x_{l',s'}}- \delta_{l',L} \frac{\partial \phi}{\partial x_{L,s'}} \left( \sum_{S \in \{0,1\}^L}  c_{l,s,L,S} + x_{l,s} + \delta_{l,L} \sum_{l''=0}^L \sum_{s'' \in \{0,1\}^{l''}} c_{l'',s'',l,s}  \right),
\end{aligned}
\end{equation}
where
\begin{equation}
\begin{aligned}
         \frac{\partial c_{l,s,L,S}}  { \partial x_{l',s'}} =& k_f f(S) \Biggl[x_{L,S} \sum_{k=0}^l \delta_{(l-k,s^{(k)}), (l',s')}   \frac{ \prod_{j=1}^{k}  r \nu(l +1 - j,m_{l+1-j}, S) }{  \prod_{j=0}^{k} \hat{K}(l-j,s^{(j)},S)} \\
         &+ \delta_{L,l'}\sum_{i=0}^l x_{l-i,s^{(i)}} \frac{ \prod_{j=1}^{i}  r \nu(l +1 - j,m_{l+1-j}, S)}{  \prod_{j=0}^{i}\hat{K}(l-j,s^{(j)},S) } \Bigl[ \delta_{(L,S), (l',s')}
         -  x_{L,S} \frac{\partial \phi}{\partial x_{L,s'}} \sum_{k=0}^i \frac{1}{\hat{K}(l-k,s^{(k)},S)} \Bigr] \Biggr], \\
\end{aligned}
\end{equation}
where
\begin{equation}
   \hat{K} (l,s,S) =  (1-\delta_{l,L}) r (1+e^{\Delta}) + \phi + \hat{k}_r(l,s,S),
\end{equation}
and
\begin{equation}
\begin{aligned}
    \frac{\partial \phi}{\partial x_{L,S}} =& \frac{\partial }{\partial x_{L,S}} \biggl( \frac{1}{2} \left( \alpha - \beta + \sqrt{ (\alpha-\beta)^2 + 4 \alpha r (1+e^{\Delta})  } \right) \biggr), \\
    =& \frac{1}{2} \left( \frac{k_f x_{0,\prmr}} {\chi - x_{0,\prmr}} f(S)  + \frac{ (2 (\alpha-\beta) + 4 r (1+e^\Delta) )\frac{k_f x_{0,\prmr}} {\chi - x_{0,\prmr}} f(S)  }{2\sqrt{ (\alpha-\beta)^2 + 4 \alpha r (1+e^{\Delta}) }} \right), \\
        =& \frac{1}{2} \frac{k_f x_{0,\prmr}} {1 - x_{0,\prmr}}  \left( 1 +  \frac{  (\alpha-\beta) + 2 r(1+e^\Delta) }{\sqrt{ (\alpha-\beta)^2 + 4 \alpha r (1+e^{\Delta}) }} \right) f(S) , \\
\end{aligned}
\end{equation}
where $ \alpha = \frac{k_f x_{0,\prmr}} {1 - x_{0,\prmr}} \sum_{S \in \{0,1\}^L} f(S) x_{L,S} $, and $ \beta =  r (1+e^{\Delta}) + k_r $.

\section{Derivation of the asymptotic analytic solution for the modified upper threshold}

In our previous study of template-directed polymerization without product inhibition~\cite{matsubara2023avoidance}, we derived a site-wise self-consistent description of the polymer composition in the asymptotic proofreading regime. Here, we use the same self-consistency relation as the starting point for obtaining the analytic upper error threshold in the present model. Let $\xi_0^{(i)}$ and $\xi_1^{(i)} = 1-\xi_0^{(i)}$ denote the fractions of polymers carrying monomer $0$ or $1$, respectively, at the $i$-th position. Let $\xi_0$ denote the fraction of full-length sequences that are the master sequence. The relation derived in Ref.~\cite{matsubara2023avoidance} is
\begin{equation} \label{eq:ideal1}
    \frac{\xi_0^{(i)}}{\xi_1^{(i)}} = \frac{(F_0^{(i)})^{L+1-i}} {(F_1^{(i)})^{L+1-i}},
\end{equation}
where
\begin{equation} \label{eq:ideal2}
        \begin{aligned}
        F_0^{(i)} &=& &e^{\Delta} \xi_{0} f_0 + e^{\Delta} (\xi_0^{(i)} - \xi_{0}) f_1 + \xi_1^{(i)} f_1, \\
        F_1^{(i)} &=& &\xi_{0} f_0 + (\xi_0^{(i)} - \xi_{0}) f_1 + e^{\Delta} \xi_1^{(i)} f_1,
    \end{aligned}
\end{equation}

We assume that $\Delta$ is small. Then $e^\Delta \sim 1 + \Delta$,
\begin{equation}
\begin{aligned}
    \frac{F_0^{(i)} }{F_1^{(i)} } =& \frac{ F^{(i)} + \Delta (\xi_0 f_0 + \xi_0^{(i)} f_1 - \xi_0 f_1)} { F^{(i)} + \Delta (1-\xi_0^{(i)})f_1} + \mathcal{O}(\Delta^2), \\
    =& (1  + \frac{\Delta}{F^{(i)}} \left(\xi_0 f_0 + \xi_0^{(i)} f_1 - \xi_0 f_1)\right) \left(1 - \frac{\Delta}{F^{(i)}} (1-\xi_0^{(i)})f_1\right) + \mathcal{O}(\Delta^2),\\
    =& 1 + \frac{1}{F^{(i)}} \left(\xi_0 f_0 + (2 \xi_0^{(i)} -  \xi_0-1) f_1\right) \Delta + \mathcal{O}(\Delta^2),
\end{aligned}
\end{equation}
where $F^{(i)} = \xi_0(f_0-f_1) +f_1$.

Then,
\begin{equation}
    \begin{aligned}
        \frac{\xi_0^{(i)}}{1-\xi_0^{(i)}} =& \frac{(F_0^{(i)})^{L+1-i}} {(F_1^{(i)})^{L+1-i}},\\
        =& \exp \left( ( L+1-i) \log(1+\mathcal{F}\Delta + \mathcal{O}(\Delta^2)) \right),\\
        =& \exp \left( ( L+1-i) \mathcal{F}\Delta + \mathcal{O}(\Delta^2) \right),
    \end{aligned}
\end{equation}
where $\mathcal{F} =  \frac{\xi_0 f_0 + (2 \xi_0^{(i)} -  \xi_0-1) f_1 }{\xi_0(f_0-f_1) +f_1}$, which is approximated as $\sim 2 \xi_0^{(i)} -1$, if we assume $\xi_0 \sim 0$. Using $\zeta^{(i)} = \frac{1}{2}(L+1-i)\Delta(2 \xi_0^{(i)} -1)$,
\begin{equation}
    \frac{2\zeta^{(i)}}{(L+1-i)\Delta}
    = \tanh (\zeta^{(i)}).
\end{equation}
A positive solution for $\zeta^{(i)}$ (i.e., $\xi_0^{(i)} > \frac{1}{2}$) exists when $(L+1-i)\Delta > 2$.
Recalling the accuracy $\acrcy = \frac{1}{L}\sum_{i=1}^L (2\xi_0^{(i)}-1)$, the condition for $\acrcy > 0$ is $\Delta L > 2$. Substituting the relation between the error rate and $\Delta$ therefore gives the modified upper error threshold
\begin{equation}
    \mu = \frac{1}{1+e^{\Delta}} < \frac{1}{1+e^{\frac{2}{L}}}.
\end{equation}

\end{document}